\documentclass[prb,aps,twocolumn,superscriptaddress]{revtex4-2}

\usepackage[pdftex]{graphicx}
\usepackage{amsbsy,amssymb,amsmath,bm,mathtools}
\usepackage{amsfonts}
\usepackage{overpic}

\usepackage{xspace}
\usepackage{bm}% bold math
\usepackage{color}
 
\usepackage{url}
\usepackage[section]{placeins}
\usepackage[colorlinks=true,linkcolor=blue,citecolor=blue]{hyperref}

\begin{document}

%\preprint{Preprint}

\title{ Coarsening of Emergent Chiral Order in a Frustrated Triangular-Lattice Magnet}

\author{Chance A. Woodson}
\affiliation{Department of Physics, University of Virginia, Charlottesville, VA 22904, USA}

\author{Ali Rayat}
\affiliation{Department of Physics, University of Virginia, Charlottesville, VA 22904, USA}

\author{Vinicius Yu Okubo}
\affiliation{Dept. Electronic Systems Engineering, Polytechnic School, University of São Paulo, Brazil}

\author{Kotaro Shimizu}
\affiliation{Department of Applied Physics, The University of Tokyo, Tokyo 113-8656, Japan}

\author{Hae Yong Kim}
\affiliation{Dept. Electronic Systems Engineering, Polytechnic School, University of São Paulo, Brazil}

\author{Gia-Wei Chern}
\affiliation{Department of Physics, University of Virginia, Charlottesville, VA 22904, USA}

\date{\today}

\begin{abstract}
Four-spin exchange on the triangular lattice stabilizes a noncoplanar tetrahedral ground state, in which the spins point toward the four vertices of a tetrahedron. Although long-range magnetic order is absent at any nonzero temperature in this two-dimensional model, the handedness of the spin arrangement can still order by breaking a discrete $\mathbb{Z}_2$ symmetry. We perform large-scale simulations of Landau--Lifshitz--Gilbert dynamics to study the coarsening of domains of opposite chirality after a quench into the chiral phase. The effective growth exponent initially exceeds the Allen--Cahn value of $1/2$ expected for a nonconserved Ising order parameter and gradually approaches it at late times. A clue to this crossover lies in the shape of the domain walls: along with smoothly curved portions, the walls contain sharp corners where nearly straight segments meet. Using contour-based image processing to identify and count these corners, we find that their density decays as a power law. We propose a phenomenological picture in which corner retraction contributes to wall shortening even where the adjoining segments have little curvature. As the corner population decreases, this contribution weakens relative to curvature-driven motion, explaining the gradual crossover toward Allen--Cahn growth.
\end{abstract}

\maketitle

\section{Introduction}

Geometrical frustration arises when the local energetic preferences of interacting degrees of freedom cannot be satisfied simultaneously, often producing highly degenerate states and unconventional forms of order~\cite{Ramirez1994,MoessnerRamirez2006,LacroixMendelsMila2011}. The triangular lattice provides one of the canonical settings for this physics. In the nearest-neighbor Heisenberg antiferromagnet, the competition among the three bonds of an elementary triangle is resolved by the coplanar $120^\circ$ structure. This order is selected in the classical model and survives substantial quantum fluctuations in the spin-$1/2$ system~\cite{Kawamura84,JolicoeurLeGuillou1989,BernuLhuillierPierre1992,CapriottiTrumperSorella1999}. Further-neighbor couplings and multiple-spin exchange substantially enlarge this landscape, allowing multisublattice, multiple-$Q$, and noncoplanar magnetic orders that possess no counterpart in an unfrustrated collinear magnet~\cite{MessioLhuillierMisguich2011}.

Multiple-spin exchange is particularly important in two-dimensional solid ${}^3$He, where strong quantum motion naturally generates cyclic permutation processes involving several spins~\cite{Roger1983}. A triangular-lattice Heisenberg model containing both two-spin and four-spin exchange interactions was introduced in this context~\cite{KuboMomoi1997,momoi97}. In an appropriate coupling regime, its classical ground state is a four-sublattice tetrahedral order in which the spins point toward the four vertices of a regular tetrahedron. Unlike the coplanar $120^\circ$ state, the tetrahedral state carries a nonzero scalar spin chirality,
\begin{equation}
    \chi_{ijk} =  \mathbf{S}_i\cdot  \left(\mathbf{S}_j\times\mathbf{S}_k\right),
\end{equation}
whose sign distinguishes two states related by time reversal. The tetrahedral state therefore possesses a discrete $Z_2$ chiral degree of freedom in addition to its continuous spin structure. In two dimensions, continuous spin-rotation symmetry cannot be spontaneously broken at finite temperature for short-ranged isotropic interactions~\cite{MerminWagner1966}, whereas the discrete chirality can remain ordered. Finite-temperature simulations of this model indeed identified a chiral phase transition with unusual critical behavior discussed in terms of weak universality~\cite{momoi97,KuboSakamotoMomoiNiki1998}.

Scalar chirality characterizes the handedness of a noncoplanar spin texture and can couple to the orbital motion of itinerant electrons~\cite{WenWilczekZee1989,OhgushiMurakamiNagaosa2000}. Closely related tetrahedral and chiral magnetic states occur in triangular-lattice Kondo-lattice, double-exchange, and spin-fermion models near quarter and three-quarter filling, where they can give rise to spontaneous anomalous or quantized Hall responses~\cite{Martin2008,Akagi2010,Kato2010,KumarVanDenBrink2010,Chern2012,BatistaLinHayamiKamiya2016}. Studies of these frustrated magnets have focused largely on which phases are stable, how they are selected, and what excitations they support. Much less is known about how chiral domains grow after a quench and whether the underlying spin texture affects their growth law.

Phase-ordering kinetics provides a framework for addressing this question~\cite{HohenbergHalperin1977,Bray1994,Puri2009,Cugliandolo2010}. The two signs of the scalar chirality label the competing domains, and local spin rearrangements can change the chirality without conserving its spatial integral. Chirality thus has the symmetry and conservation properties of a nonconserved Ising order parameter. If the motion of chiral domain walls is governed by curvature, the Allen--Cahn mechanism predicts that the characteristic domain size grows as $L(t)\sim t^{1/2}$~\cite{AllenCahn1979,Bray1994}. The time dependence of $L(t)$ therefore provides a direct test of this prediction and can reveal a crossover in the growth kinetics. Rescaling distances by $L(t)$ tests a separate property: whether the domain patterns are statistically self-similar during coarsening~\cite{OhtaJasnowKawasaki1982,Bray1994}. Where the growth law departs from the Allen--Cahn prediction, following the evolution of the domain walls can help identify which interfacial processes contribute to that departure~\cite{FialkowskiHolyst2002,SiciliaArenzonBrayCugliandolo2007}.

The chiral transition considered here poses a distinctive phase-ordering problem. Its $Z_2$ order parameter is not a microscopic Ising variable, but a composite of three continuous vector spins. A chiral domain wall therefore represents a spatial reconstruction of the underlying noncoplanar spin texture, and its motion need not reduce to the local relaxation of an autonomous scalar field. More generally, frustrated magnets often support discrete or vestigial orders that emerge from microscopic degrees of freedom with a larger continuous symmetry~\cite{ChandraColemanLarkin1990,FernandesOrthSchmalian2019}.

Recent studies of chiral-domain formation in an itinerant triangular-lattice magnet and Ising-nematic coarsening in the frustrated $J_1$--$J_2$ Heisenberg model provide related examples of such emergent-order dynamics~\cite{fan24,YangLiuFernandesChern2025}. For frustrated magnetism, these coarsening problems complement the traditional emphasis on equilibrium phase diagrams by revealing how complex ordered textures are assembled after a quench. Conversely, for phase-ordering theory, they introduce emergent discrete fields whose kinetics remain inseparably tied to the underlying continuous spins.

In this work, we investigate the coarsening of chiral domains in the classical triangular-lattice Heisenberg model with four-spin exchange~\cite{KuboMomoi1997,momoi97}. Although the chiral order parameter is Ising-like, the motion of a domain wall requires the rearrangement of the underlying vector spins. To examine how this distinction affects coarsening, we quench the system from a disordered spin configuration into the chiral phase and follow its evolution with Landau--Lifshitz--Gilbert dynamics. We extract the characteristic domain size $L(t)$ from spatial correlations of the chirality and use a complementary contour analysis to quantify sharp corners along the domain walls.

The growth of $L(t)$ crosses over from an early regime with an effective exponent above $1/2$ toward the Allen--Cahn law at late times. Despite this changing exponent, the chiral correlations exhibit dynamical scaling when distances are rescaled by $L(t)$. Over the course of coarsening, the density of sharp corners decays algebraically. To relate this change in wall morphology to the growth crossover, we examine the spin configurations near corners at the lattice scale and the orientation dependence of the wall tension. These results motivate a phenomenological picture in which corner retraction shortens nearly straight wall segments, while curvature drives the motion of smoother portions of the walls. As the corner population declines, the latter mechanism becomes dominant in this picture.

The remainder of this paper is organized as follows. In Sec.~\ref{sec:model}, we introduce the triangular-lattice spin model and discuss its tetrahedral ground state, scalar chirality, and two degenerate chiral sectors. Section~\ref{sec:coarsening} describes the Landau--Lifshitz--Gilbert dynamics and quench protocol, followed by an analysis of chiral-domain formation, correlation functions, dynamic scaling, and the time-dependent domain size. In Sec.~\ref{sec:corners}, we identify sharp corners from the domain contours and quantify the decay of their population. Section~\ref{sec:corner-physics} examines their microscopic structure and local stability and develops an anisotropic-interface description of their morphology. Section~\ref{sec:coarsening-crossover} relates the loss of wall length at corners and along curved segments to the crossover in domain growth. Finally, Sec.~\ref{sec:conclusion} summarizes the results and discusses their implications for coarsening of emergent order in frustrated magnets.

\section{Model and Tetrahedral Chiral Order}
\label{sec:model}

\begin{figure}[b]
    \centering
    \includegraphics[width=0.8\columnwidth]{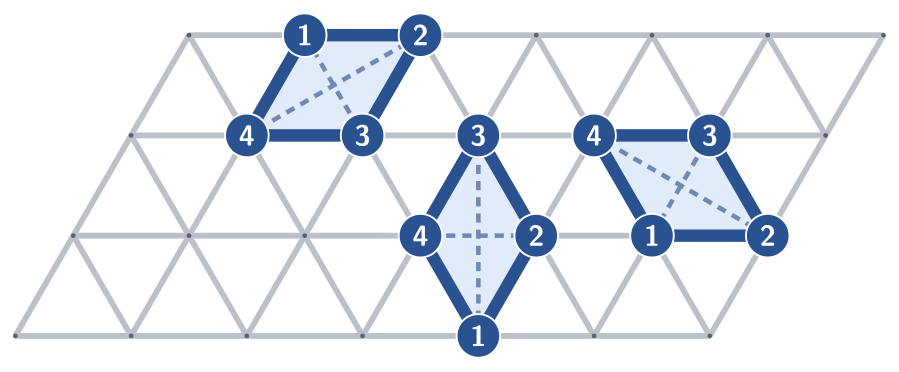}
    \caption{Triangular-lattice geometry of the four-spin exchange interaction. The light-gray lines show the nearest-neighbor bonds of the underlying triangular lattice, while the three shaded rhombi represent the symmetry-related orientations of a diamond plaquette $p$. For each orientation, the four sites are labeled consecutively around the perimeter. The solid dark-blue lines outline the plaquette, and the dashed lines indicate the two diagonal pairs $(1,3)$ and $(2,4)$ appearing in the definition of the four-spin interaction $T_p$.}
    \label{fig:four-spin-plaquettes}
\end{figure}

We consider the classical limit of a multiple-spin-exchange model on the triangular lattice, originally introduced in the context of nuclear magnetism in two-dimensional solid ${}^{3}$He~\cite{Roger1983,KuboMomoi1997,momoi97}. In the microscopic spin-$1/2$ formulation, two- and three-particle exchange processes can be combined into an effective pairwise interaction, whereas cyclic exchange of four particles generates genuine four-spin couplings. The resulting Hamiltonian is
\begin{equation}
\mathcal{H}
=
J \sum_{\langle i j \rangle}
\mathbf{S}_i\cdot\mathbf{S}_j
+
K \sum_p \mathcal{T}_p ,
\label{eq:Hamiltonian}
\end{equation}
where $\langle ij\rangle$ runs over nearest-neighbor bonds and $p$ labels the elementary diamond plaquettes formed by two adjacent triangles. In the present study, $\mathbf{S}_i$ is treated as a three-component classical unit vector. We focus on the regime in which the positive four-spin coupling $K$ stabilizes tetrahedral order.

The triangular lattice contains three symmetry-related orientations of the diamond plaquette, as illustrated in Fig.~\ref{fig:four-spin-plaquettes}. Labeling its four vertices consecutively by $(1,2,3,4)$, the cyclic-exchange contribution can be expressed as
\begin{align}
\mathcal{T}_p
&=
\sum_{1\leq i<j\leq 4}
\mathbf{S}_i\cdot\mathbf{S}_j
+
(\mathbf{S}_1\cdot\mathbf{S}_2)
(\mathbf{S}_3\cdot\mathbf{S}_4)
\nonumber\\
&\quad+
(\mathbf{S}_1\cdot\mathbf{S}_4)
(\mathbf{S}_2\cdot\mathbf{S}_3)
-
(\mathbf{S}_1\cdot\mathbf{S}_3)
(\mathbf{S}_2\cdot\mathbf{S}_4).
\label{eq:fourspin}
\end{align}
The first term contains all six pairwise scalar products among the four spins. The remaining terms couple the three inequivalent pairings of opposite bonds, with $(1,3)$ and $(2,4)$ denoting the two diagonals shown by the dashed lines in Fig.~\ref{fig:four-spin-plaquettes}. The sum in Eq.~\eqref{eq:Hamiltonian} includes all plaquettes in each of the three orientations, thereby preserving the full point-group symmetry of the triangular lattice.

\begin{figure}[t]
    \centering
    \includegraphics[width=\columnwidth]{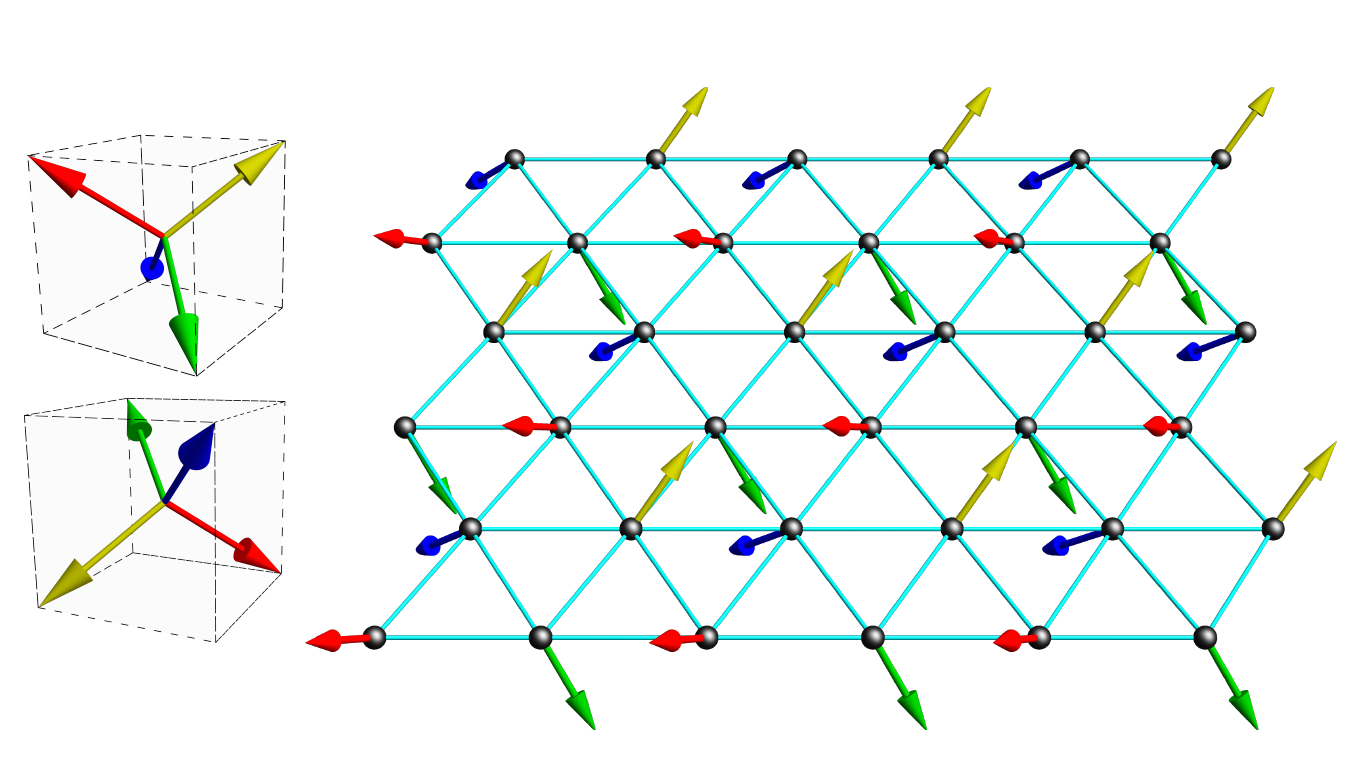}
    \caption{Four-sublattice tetrahedral magnetic order on the triangular lattice. The right panel shows the real-space spin configuration, with the four sublattices distinguished by the arrow colors. The spins on these sublattices point toward the four vertices of a regular tetrahedron. The upper and lower spin-space diagrams on the left show the two tetrahedral configurations related by time reversal. Reversal of all four spins changes the sign of the scalar spin chirality, giving rise to two degenerate $Z_2$ chiral sectors.}
    \label{fig:tetrahedral-order}
\end{figure}

For sufficiently strong four-spin exchange, the classical ground state is the four-sublattice tetrahedral configuration shown in Fig.~\ref{fig:tetrahedral-order}~\cite{KuboMomoi1997,momoi97}. At $J=0$ this state is an exact classical ground state, and it remains stable over a finite interval of $J/K$. Denoting the four sublattice spins by $\mathbf{S}_\mu$, their defining relations are
\begin{equation}
\mathbf{S}_\mu\cdot\mathbf{S}_\nu=-\frac{1}{3}
\quad (\mu\neq\nu),
\qquad
\sum_{\mu=1}^{4}\mathbf{S}_\mu=0.
\label{eq:tetrahedral}
\end{equation}
Thus, the four spin directions point toward the vertices of a regular tetrahedron and produce no net magnetization. The magnetic unit cell contains four lattice sites and is therefore quadrupled relative to the crystallographic unit cell.

Equivalently, the tetrahedral state can be viewed as an equal-amplitude triple-$\mathbf{Q}$ order constructed from the three symmetry-related $M$ points of the triangular-lattice Brillouin zone. Up to a global spin rotation and a choice of phases, it may be represented as
\begin{equation}
\mathbf{S}_i^{(0)}
=
\frac{1}{\sqrt{3}}
\sum_{\nu=1}^{3}
\hat{\mathbf{e}}_\nu
\cos\left(\mathbf{Q}_\nu\cdot\mathbf{r}_i\right),
\label{eq:tripleQ}
\end{equation}
where $\mathbf{Q}_\nu$ are the three $M$-point ordering wave vectors and the vectors $\hat{\mathbf{e}}_\nu$ form an orthonormal basis in spin space. The four sign combinations generated by these commensurate modulations produce the four tetrahedral spin directions.

The tetrahedral texture carries a uniform scalar chirality on the elementary triangles, with its sign determined by the handedness of the spin configuration. Apart from continuous global spin rotations, the ground-state manifold therefore contains two disconnected sectors with opposite chirality. They are mapped into one another by time reversal, $\mathbf{S}_i\rightarrow-\mathbf{S}_i$, as illustrated by the two spin-space configurations in Fig.~\ref{fig:tetrahedral-order}. The sign of the chirality consequently defines an emergent $\mathbb{Z}_2$ variable, even though the microscopic degrees of freedom are continuous Heisenberg spins.

At nonzero temperature, long-range tetrahedral spin order is prohibited by the continuous spin-rotation symmetry in two dimensions~\cite{MerminWagner1966}. The discrete chiral symmetry, however, can still be spontaneously broken, allowing a phase with long-range chiral order but only short-ranged spin correlations. Classical Monte Carlo simulations of the four-spin model found a continuous finite-temperature transition of this type~\cite{momoi97}. The reported exponent ratios, $\beta/\nu=0.13(2)$ and $\gamma/\nu=1.75(5)$, are consistent with the two-dimensional Ising values $1/8$ and $7/4$, whereas the estimates $\alpha=0.62(5)$ and $\nu=0.69(3)$ differ substantially from the conventional Ising exponents. The transition was therefore interpreted as Ising-like in the sense of weak universality, rather than as an ordinary two-dimensional Ising critical point.

This separation between the continuous microscopic spins and the emergent discrete chiral order is central to the nonequilibrium problem considered below. Following a quench into the chiral phase, regions belonging to the two $\mathbb{Z}_2$ sectors form competing domains, while their interfaces must evolve through the collective rearrangement of the underlying tetrahedral spin texture.

\section{Chiral-Domain Coarsening after a Quench}
\label{sec:coarsening}

\begin{figure*}[t]
    \centering
    \includegraphics[width=\textwidth]{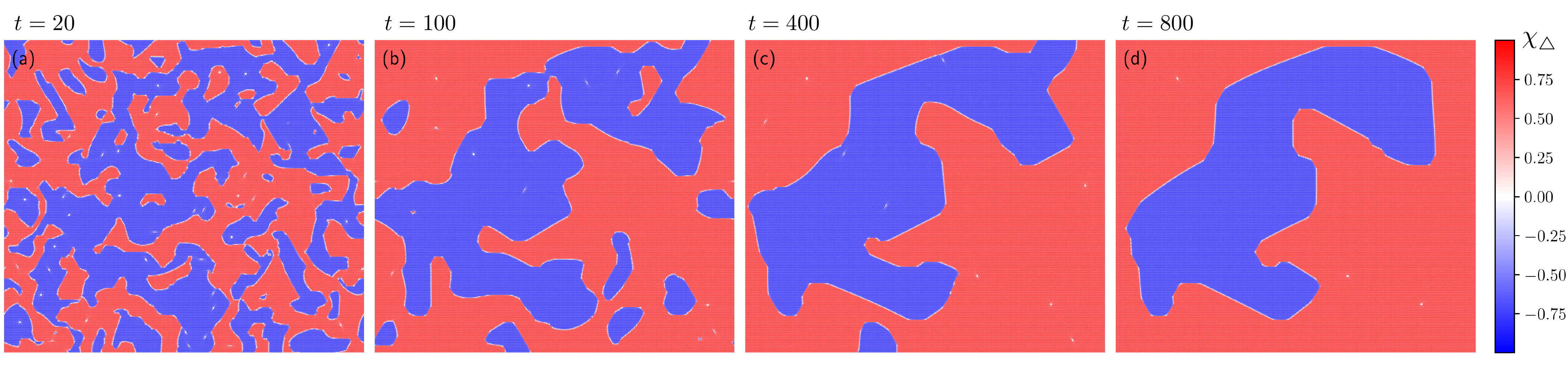}
    \caption{Real-space evolution of the scalar-chirality field following a quench from a disordered initial state into the tetrahedral phase of the model with $J = K = 1$. The snapshots correspond to (a) $t=20$, (b) $t=100$, (c) $t=400$, and (d) $t=800$. Red and blue denote regions with opposite signs of the scalar chirality and hence the two symmetry-related $Z_2$ sectors. The progressive increase in the characteristic domain size demonstrates chiral-domain coarsening, while the domain boundaries retain conspicuous sharp corners throughout the evolution.}
    \label{fig:chiral-domain-evolution}
\end{figure*}

\subsection{Spin dynamics and quench protocol}
\label{subsec:llg-protocol}

Each quench begins with independently randomized spin orientations representative of a high-temperature paramagnet. We follow the development of local tetrahedral spin correlations and the coarsening of domains of opposite chirality after the quench. The microscopic dynamics includes both precession about the local field and relaxation toward it.

For classical unit spins, the deterministic part of the LLG equation is
\begin{equation}
	\frac{d\mathbf{S}_i}{dt} = -\gamma\,\mathbf{S}_i\times\mathbf{H}_i + \alpha\,\mathbf{S}_i\times\frac{d\mathbf{S}_i}{dt},
\label{eq:llg}
\end{equation}
where $\gamma$ sets the microscopic time scale and $\alpha$ is the Gilbert damping coefficient. The first term describes precession about the local field, whereas the second introduces dissipative relaxation. The dynamics preserves the spin-length constraint $|\mathbf{S}_i|=1$ and, in the absence of thermal noise, drives the system toward configurations of progressively lower energy.

The local field is obtained directly from the spin Hamiltonian,
\begin{equation}
\mathbf{H}_i
=
-\frac{\partial\mathcal{H}}{\partial\mathbf{S}_i}.
\label{eq:local-field}
\end{equation}
It contains the conventional pairwise exchange field together with nonlinear contributions from every four-spin plaquette containing site $i$. Equation~\eqref{eq:llg} thus combines precessional spin motion with dissipative energy relaxation and provides a standard semiclassical description of atomistic spin dynamics~\cite{lakshmanan11}.

We integrate the spin equations on periodic triangular lattices using a semi-implicit scheme~\cite{Mentink10}. The Gilbert damping is $\alpha=0.1$ and the integration step is $\Delta t=0.01$, with $\gamma$ absorbed into the time unit. The elapsed simulation time after $n$ steps is $t=n\Delta t$. The quench temperature is $k_{\rm B}T=0.1J$. At finite bath temperature the stochastic LLG formulation adds a fluctuating field to the Hamiltonian field in Eq.~\eqref{eq:local-field}~\cite{Brown1963,Mentink10}. The snapshots in Fig.~\ref{fig:chiral-domain-evolution} use a $400\times400$ lattice with $J=K=1$; the other quench data use $200\times200$ lattices. The energy minimizations in Sec.~\ref{subsec:interface-free-energy} are separate fixed-boundary calculations at $J=0$, $K=1$.

\subsection{Development of tetrahedral and chiral order}
\label{subsec:order-development}

To follow the emergent $Z_2$ order, we evaluate the scalar chirality on every elementary triangle at each simulation time. The vertices of both upward- and downward-pointing triangles are traversed with the same counterclockwise convention, so that a uniform tetrahedral state carries the same chirality sign throughout the lattice. The resulting plaquette-resolved field retains both the sign and magnitude of the local chirality and provides a direct real-space representation of the evolving chiral domains.

Representative snapshots are shown in Fig.~\ref{fig:chiral-domain-evolution}. Shortly after the quench, the system consists of a dense mixture of small domains with positive and negative chirality. These domains merge and disappear as the evolution proceeds, producing a steadily increasing characteristic length scale. The interfaces, however, are not uniformly smooth: many domains contain nearly straight segments joined by pronounced sharp corners. This feature persists well into the coarsening regime and motivates the geometric analysis presented in Sec.~\ref{sec:corners}.

The development of the underlying tetrahedral spin correlations can be monitored independently through the equal-time spin structure factor,
\begin{align}
 S(\mathbf{q},t) &= \frac{1}{N} \left\langle \left| \sum_i \mathbf{S}_i(t) e^{i\mathbf{q}\cdot\mathbf{r}_i} \right|^2 \right\rangle  \nonumber \\
	&=  \frac{1}{N} \left\langle \sum_{i,j} \mathbf{S}_i(t)\cdot\mathbf{S}_j(t)\, e^{i\mathbf{q}\cdot(\mathbf{r}_i-\mathbf{r}_j)} \right\rangle,
\label{eq:spin-structure-factor}
\end{align}
where $N$ is the number of lattice sites and $\langle\cdots\rangle$ denotes an average over independent quenches. As discussed in Sec.~\ref{sec:model}, the tetrahedral state is an equal-amplitude triple-$\mathbf{Q}$ order constructed from the three symmetry-related $M$ points of the triangular-lattice Brillouin zone.

\begin{figure}[t]
    \centering
    \includegraphics[width=0.98\columnwidth]{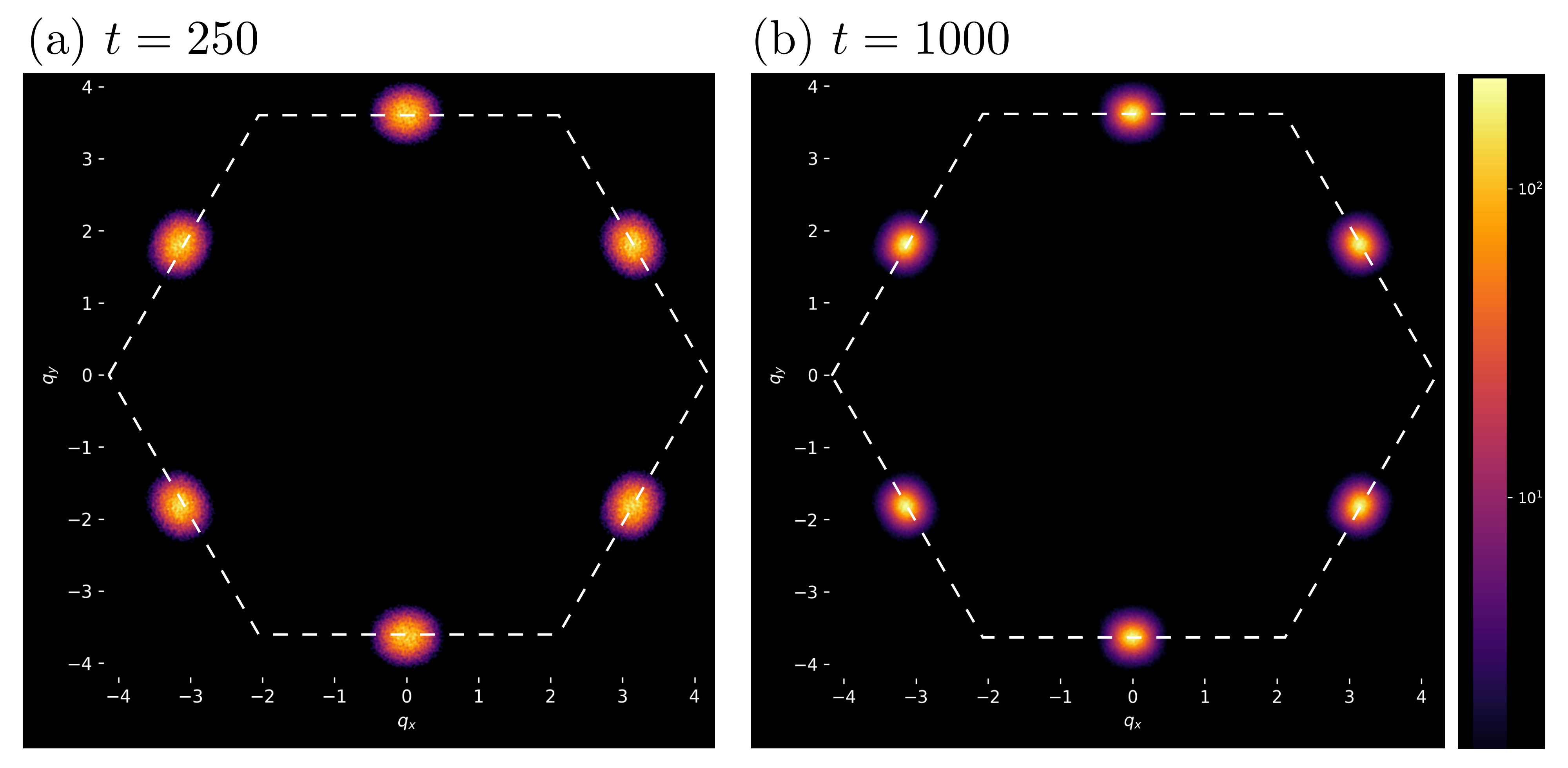}
    \caption{Equal-time spin structure factor $S(\mathbf{q},t)$ at (a) $t=250$ and (b) $t=1000$ following the quench. The dashed hexagon marks the first Brillouin zone, and the color scale is logarithmic. Six peaks develop at the edge centers of the Brillouin zone, corresponding to the three symmetry-related $M$-point ordering wave vectors and their inversion partners. Their increasing intensity and progressive narrowing demonstrate the growth of tetrahedral magnetic correlations with the characteristic triple-$\mathbf{Q}$ structure.}
    \label{fig:spin-structure-factor}
\end{figure}

Figure~\ref{fig:spin-structure-factor} shows $S(\mathbf{q},t)$ at two representative stages of the evolution. Six peaks appear at the edge centers of the first Brillouin zone, corresponding to the three inequivalent $M$-point wave vectors and their inversion partners. The simultaneous presence of all three pairs is characteristic of the tetrahedral triple-$\mathbf{Q}$ structure. As time increases, the peaks become sharper and more intense, demonstrating the growth of tetrahedral correlations. Because the structure factor is invariant under time reversal, it does not distinguish the two chiral sectors; their spatial organization is instead encoded in the real-space chirality field shown in Fig.~\ref{fig:chiral-domain-evolution}.

\subsection{Dynamical scaling and domain growth}
\label{subsec:chiral-scaling}

\begin{figure}[t]
    \centering
    \includegraphics[width=\columnwidth]{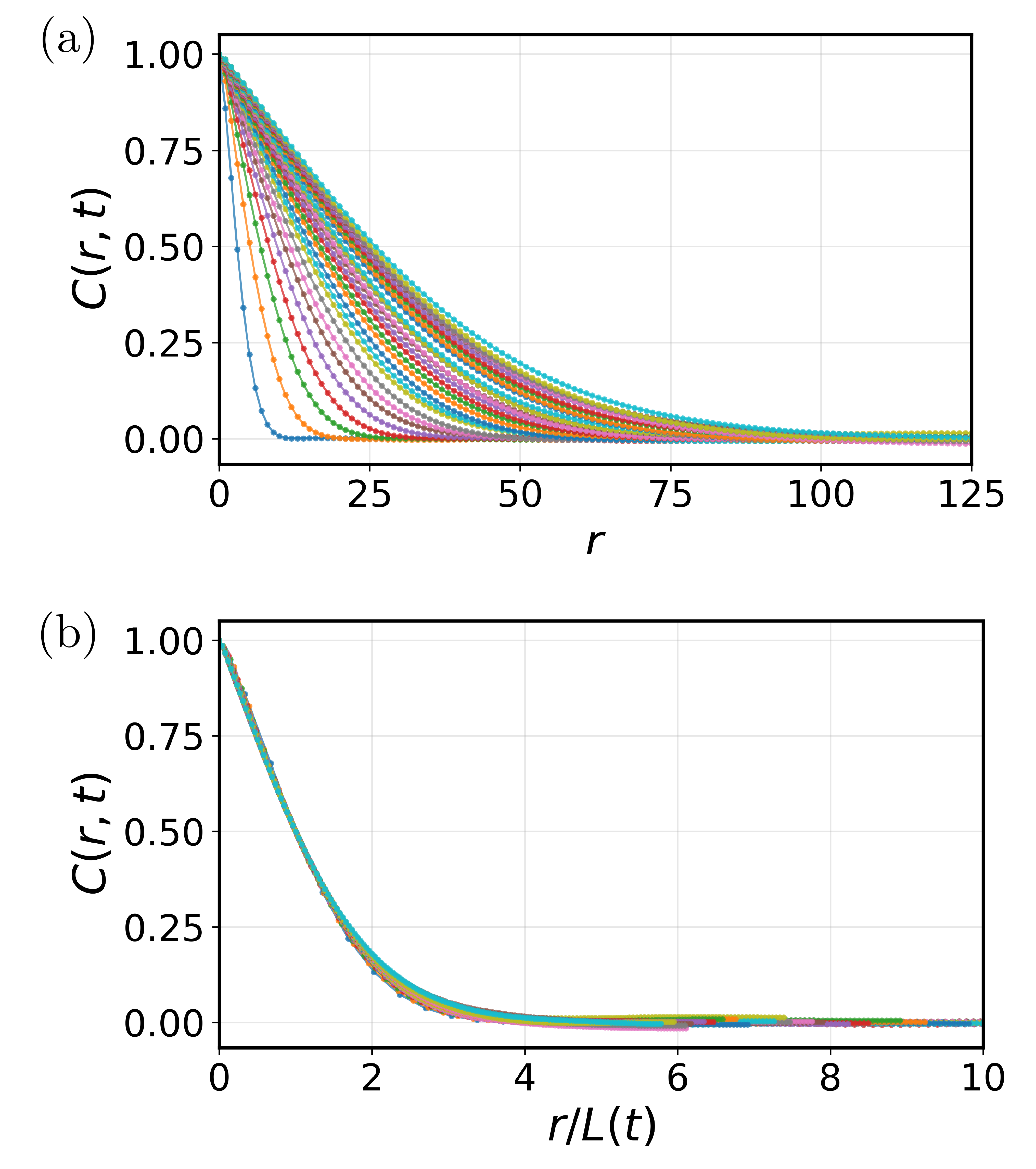}
    \caption{Equal-time correlation function of the scalar chirality during domain coarsening. (a) The normalized correlation function $C(r,t)$ is shown at successive times after the quench. Its increasingly slow decay with distance reflects the growth of the characteristic chiral-domain size. (b) The same correlation functions plotted against the scaled distance $r/L(t)$, where $L(t)$ is defined by $C[L(t),t]=1/2$. The collapse of the curves onto an approximately time-independent scaling function demonstrates dynamical scaling of the chiral-domain pattern.}
    \label{fig:chiral-correlation}
\end{figure}

We quantify the coarsening process using the equal-time correlation function of the local chirality,
\begin{equation}
	C(r,t) = \frac{ \left\langle \chi(\mathbf{x},t)\, \chi(\mathbf{x}+\mathbf{r},t) \right\rangle }
	{ \left\langle \chi^2(\mathbf{x},t) \right\rangle }.
\label{eq:chirality-correlation}
\end{equation}
Here, the average is taken over plaquette positions $\mathbf{x}$ and over lattice displacements with magnitude $r$, followed by an ensemble average over independent initial conditions. The normalization ensures that $C(0,t)=1$. Its decay measures the loss of correlation between the local chiralities of separated plaquettes; both their signs and their magnitudes enter this average.

As shown in Fig.~\ref{fig:chiral-correlation}(a), the correlation function broadens steadily with time, reflecting the growth of the characteristic distance between domain walls. We determine the corresponding domain size $L(t)$ from the half-height condition $C(L(t),t)=1/2$. Because the correlation function is sampled only at discrete lattice separations, the crossing is obtained by interpolation between the two neighboring values of $r$. This procedure provides a stable measure of the evolving domain scale.

Once $L(t)$ has been determined, the correlation functions at different times can be compared using the scaled distance $r/L(t)$. As shown in Fig.~\ref{fig:chiral-correlation}(b), the curves collapse onto a common scaling function, consistent with the dynamical scaling form
\begin{equation}
	C(r,t) = f\!\left(\frac{r}{L(t)}\right),
\label{eq:dynamical-scaling}
\end{equation}
where $f(x)$ is approximately independent of time. The collapse indicates that the large-scale domain morphology remains statistically self-similar throughout the evolution. Importantly, such dynamical scaling does not require $L(t)$ itself to obey a single power law over the entire coarsening process.

To interpret the growth law extracted from the chiral correlation function, it is useful to first recall the standard theory of domain coarsening for a nonconserved Ising order parameter. At the coarse-grained level, the two symmetry-related phases may be represented by a scalar field $\phi(\mathbf{r},t)$ governed by the phenomenological $\phi^4$ free energy
\begin{equation}
	\mathcal{F}[\phi] = \int d^2r \left[ \frac{c}{2}|\boldsymbol{\nabla}\phi|^2 + \frac{u}{4}\left(\phi^2-\phi_0^2\right)^2 \right].
\label{eq:phi4-free-energy}
\end{equation}
The double-well potential selects the two ordered states $\phi=\pm\phi_0$, while the gradient term penalizes spatial variations and gives a finite tension to the domain walls separating them.

\begin{figure}[t]
    \centering
    \includegraphics[width=\columnwidth]{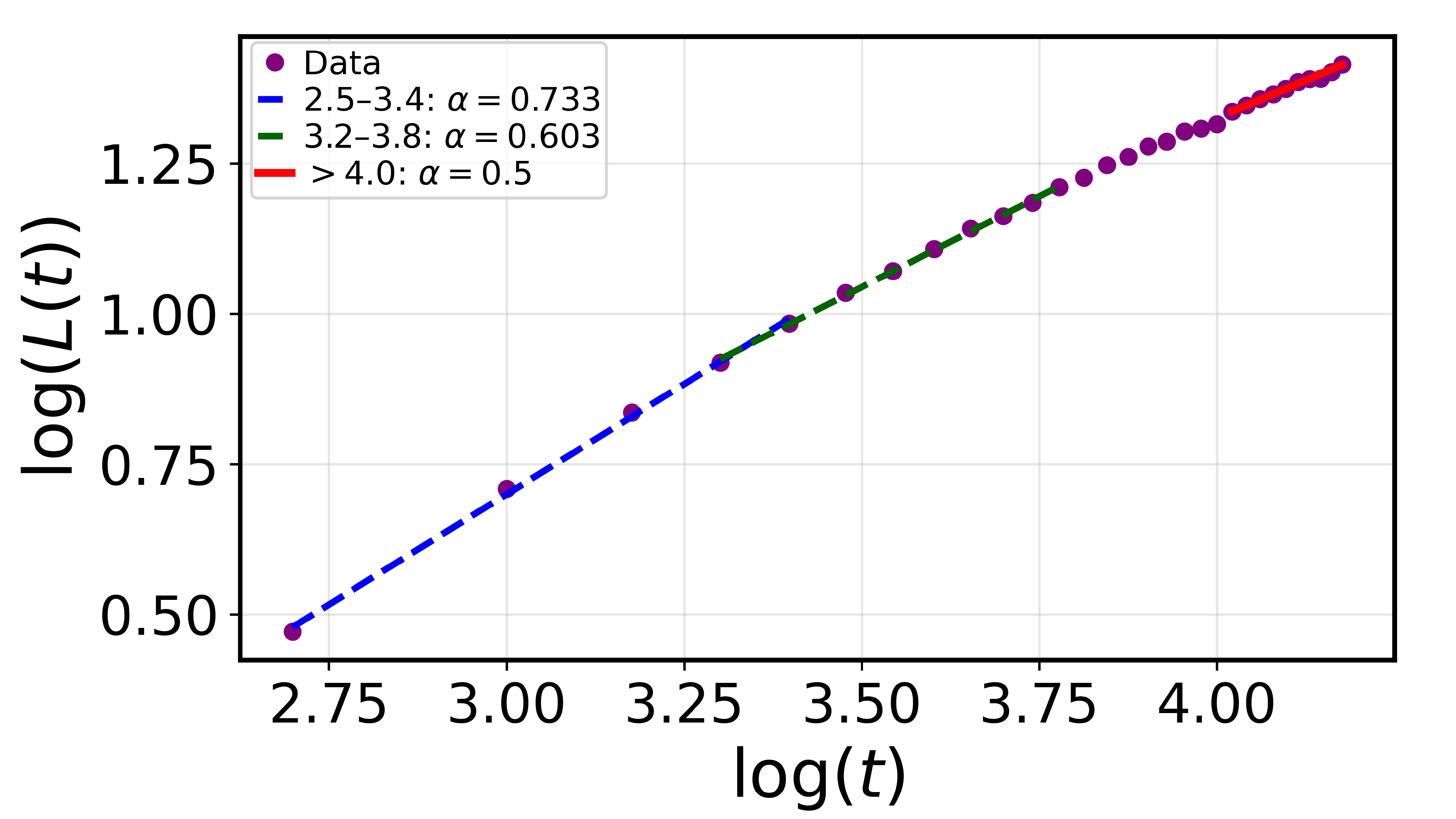}
    \caption{Characteristic chiral-domain size $L(t)$ obtained from $C[L(t),t]=1/2$. On logarithmic axes the local slope is the effective growth exponent. The lines indicate slopes of approximately $0.73$ and $0.60$ over the earlier intervals marked in the legend; the late-time data are consistent with a slope of $1/2$.}
    \label{fig:domain-growth-law}
\end{figure}

For a nonconserved order parameter, the simplest time-dependent Ginzburg--Landau dynamics is purely relaxational,
\begin{equation}
\frac{\partial\phi(\mathbf r,t)}{\partial t}
=-\Gamma\frac{\delta\mathcal F}{\delta\phi(\mathbf r,t)},
\label{eq:model-a-dynamics}
\end{equation}
where $\Gamma>0$ is a kinetic coefficient. This dynamics, conventionally referred to as Model A, allows the order parameter to relax locally without requiring transport over macroscopic distances~\cite{Bray1994,Puri2009}.

In the sharp-interface limit, Eq.~\eqref{eq:model-a-dynamics} yields the isotropic Allen--Cahn relation~\cite{AllenCahn1979,Bray1994},
\begin{equation}
v_n=-M\sigma\kappa,
\label{eq:iso-allen-cahn}
\end{equation}
where $M>0$ is the wall mobility, $\sigma$ is the line tension, $v_n$ is the outward normal velocity, and $\kappa$ is the curvature, taken positive for a convex domain. The negative sign describes inward motion of a convex interface, reducing its length and interfacial energy. For a statistically self-similar domain pattern, the characteristic speed and curvature scale as $|v_n|\sim dL/dt$ and $|\kappa|\sim1/L$. Absorbing time-independent geometrical factors into a positive coarsening coefficient $D\propto M\sigma$ gives
\begin{equation}
\frac{dL}{dt}\sim\frac{D}{L}.
\label{eq:allen-cahn-growth-rate}
\end{equation}
For constant $D$, integration yields the familiar Allen--Cahn growth law $L(t)\sim(Dt)^{1/2}$. Although $D$ has the dimensions of a diffusion constant, it characterizes curvature-driven interfacial relaxation rather than transport of a conserved order parameter. Equation~\eqref{eq:allen-cahn-growth-rate} provides the reference kinetics for the crossover discussed in Sec.~\ref{sec:coarsening-crossover}.

The domain size in Fig.~\ref{fig:domain-growth-law} does not follow a single power law over the full time window. We characterize the crossover by the local logarithmic slope
\begin{equation}
\alpha_{\rm eff}(t)=\frac{d\ln L(t)}{d\ln t}.
\label{eq:time-dependent-growth}
\end{equation}
Over the first two intervals marked in Fig.~\ref{fig:domain-growth-law}, the slopes are approximately $0.73$ and $0.60$. At the latest times the slope is consistent with $1/2$. The gradual change in slope indicates a crossover, rather than successive regimes with distinct asymptotic exponents.

The late-time kinetics is therefore consistent with the Allen--Cahn law despite the composite nature of the chiral order parameter. The larger early slope is not accounted for by the same law with a constant coarsening coefficient. The snapshots suggest where to look for the difference: alongside curved walls, they show sharp corners joining segments with little curvature. We next quantify how the population of these corners evolves.

\section{Detection and Dynamics of Sharp Corners}
\label{sec:corners}

\begin{figure*}[t]
    \centering
    \includegraphics[width=\textwidth]{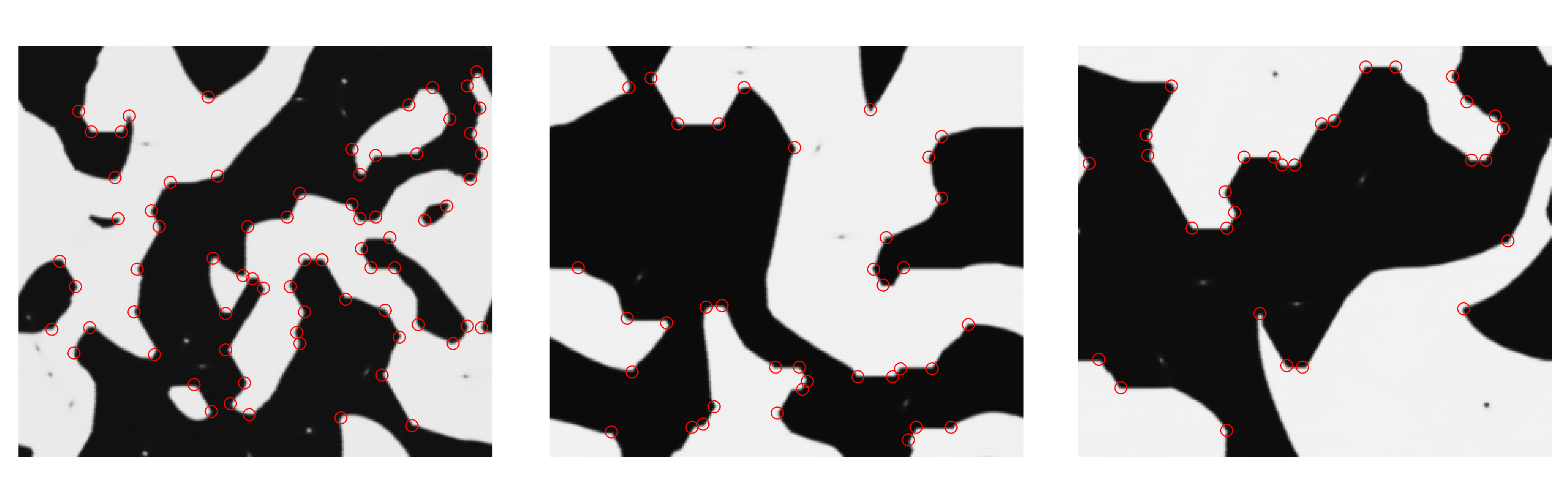}
    \caption{Representative application of the contour-based corner detector to chiral-domain configurations at three successive stages of coarsening, with time increasing from left to right. Black and white regions denote the two chiral sectors, and the red circles mark the corners identified from local maxima of the scale-evolution response in Eq.~\eqref{eq:corner-response}. The detector localizes abrupt changes in the direction of the domain boundaries while leaving smoothly varying portions of the interfaces unmarked. The progressive reduction in the number of detected corners is evident as the domains grow.}
    \label{fig:corner-identification}
\end{figure*}

The sharp corners visible in Fig.~\ref{fig:chiral-domain-evolution} provide a second measure of the evolving domain pattern. Whereas the correlation length characterizes the separation of walls, a corner count is sensitive to abrupt changes in direction along an individual wall. We identify such changes from the domain contours and examine how their abundance depends on time and on the detection threshold.

\subsection{Contour-based corner identification}
\label{subsec:corner-detection}

Our starting point is the boundary between regions of opposite chirality. A contour-based detector assigns each corner to a specific point on this boundary, allowing the same geometrical criterion to be applied throughout the quench. Gray-scale methods such as Harris and SUSAN detect local intensity variations~\cite{harris1988,smith1997}, but need not place each detected point on a domain boundary. Contour-based detection is more appropriate for the binary chiral-domain pattern: representing each boundary as an ordered sequence of points allows directional changes to be analyzed along the interface and assigns every corner a definite wall position.

The plaquette chirality is first linearly interpolated onto a rectangular grid with four times the original linear resolution (i.e., $4 \times 4$ subpixels per plaquette). Denoting this field by $\chi_{\rm int}(\mathbf r)$, we suppress staircase and directionality artifacts from the lattice and pixel sampling using a two-dimensional Gaussian filter,
\begin{equation}
\overline{\chi}(\mathbf{r})
=
\int d^2r'\,
G(\mathbf{r}-\mathbf{r}')
\chi_{\rm int}(\mathbf{r}').
\label{eq:image-gaussian-filter}
\end{equation}
Here, $G(\mathbf{r})=(2\pi\sigma_{\rm img}^2)^{-1}\exp[-|\mathbf{r}|^2/(2\sigma_{\rm img}^2)]$ is a normalized two-dimensional Gaussian function. In the numerical implementation, the convolution in Eq.~\eqref{eq:image-gaussian-filter} is evaluated as a normalized sum over fine-grid pixels. The width $\sigma_{\rm img}$ is the standard deviation of the Gaussian kernel and sets the spatial range over which neighboring pixels are averaged. We use $\sigma_{\rm img}=2$, measured in units of the fine-grid pixel spacing. This filtering removes variations on the scale of a few pixels while leaving the larger-scale domain geometry essentially unchanged.

The sign of the smoothed chirality defines a binary image, $B(\mathbf r)=\Theta[\overline{\chi}(\mathbf r)]$. We extract its domain boundaries with the Suzuki--Abe border-following algorithm~\cite{suzuki1985}, implemented by OpenCV's \texttt{findContours}. The method distinguishes outer boundaries from enclosed holes and represents each wall as an ordered discrete curve $\mathbf C(u)=[X(u),Y(u)]$, where $u$ labels successive contour pixels.

Corners along the extracted contours are identified using the scale-evolution difference method of Ref.~\cite{zhang2009}. For each contour, we construct a Gaussian-smoothed curve,
\begin{equation}
\mathbf{C}_{\sigma}(u)
=
\sum_{u'}
g_{\sigma}(u-u')\mathbf{C}(u').
\label{eq:contour-gaussian-filter}
\end{equation}
Here, $g_{\sigma}(s)=(\sqrt{2\pi}\sigma)^{-1}\exp[-s^2/(2\sigma^2)]$ is a normalized one-dimensional Gaussian function applied along the ordered contour. For closed contours, the index difference $u-u'$ is evaluated modulo the contour perimeter. 
The width $\sigma$ is measured in contour samples and should not be confused with the image-filtering width $\sigma_{\rm img}$ in Eq.~\eqref{eq:image-gaussian-filter}. The corner response is obtained by comparing contours smoothed at the two scales $\sigma$ and $m\sigma$,
\begin{equation}
\begin{aligned}
D_{\sigma,m}(u)
&=
\left\|
\mathbf{C}_{m\sigma}(u)
-
\mathbf{C}_{\sigma}(u)
\right\|_2\\
&=
\left\|
\left[
\left(g_{m\sigma}-g_{\sigma}\right)
\ast\mathbf{C}
\right](u)
\right\|_2 .
\end{aligned}
\label{eq:corner-response}
\end{equation}
Thus, $D_{\sigma,m}(u)$ is the magnitude of the difference-of-Gaussians response evaluated along the interface.

Gaussian smoothing has little effect on a locally straight contour, so the curves obtained at the two smoothing scales nearly coincide and $D_{\sigma,m}(u)$ remains small. Near a sharp turn, by contrast, the larger-scale filter rounds the contour more strongly than the smaller-scale filter, producing a pronounced displacement between the two smoothed curves. A corner therefore appears as a local maximum of $D_{\sigma,m}(u)$. Because this construction compares two smoothed contours rather than explicitly differentiating a discrete pixel path, it is less sensitive to pixel-scale noise than a direct numerical estimate of the curvature~\cite{zhang2009,awrangjeb2012}.

We use $\sigma=4$ contour samples, chosen empirically to suppress noise-induced detections, and the scale ratio $m=1.5$ recommended in Ref.~\cite{zhang2009}. Candidate corners are local maxima of $D_{\sigma,m}(u)$ above a threshold $\tau$. Unless otherwise stated, $\tau=0.65$, selected by comparison with visually apparent sharp turns. Unless otherwise stated, $\tau=0.65$ (in fine-grid pixel units), selected by comparison with visually apparent sharp turns.
Lower thresholds admit residual contour roughness, whereas excessively high thresholds reject less acute corners. Section~\ref{subsec:corner-decay} examines the sensitivity of the fitted decay exponent to this choice.

Representative detection results are shown in Fig.~\ref{fig:corner-identification}. The identified points coincide closely with visually apparent junctions between relatively straight or gently curved interface segments. The algorithm also resolves pairs of nearby corners bounding short wall segments, rather than replacing the entire structure by a single broad feature. At earlier times the domain pattern contains a dense population of such corners. Their number decreases substantially as coarsening proceeds, although clearly defined sharp turns remain visible even at the latest time shown. Having established a systematic procedure for locating these structures, we next quantify the temporal decay of their population.

\subsection{Algebraic decay of the corner population}
\label{subsec:corner-decay}

\begin{figure}[t]
    \centering
    \includegraphics[width=\columnwidth]{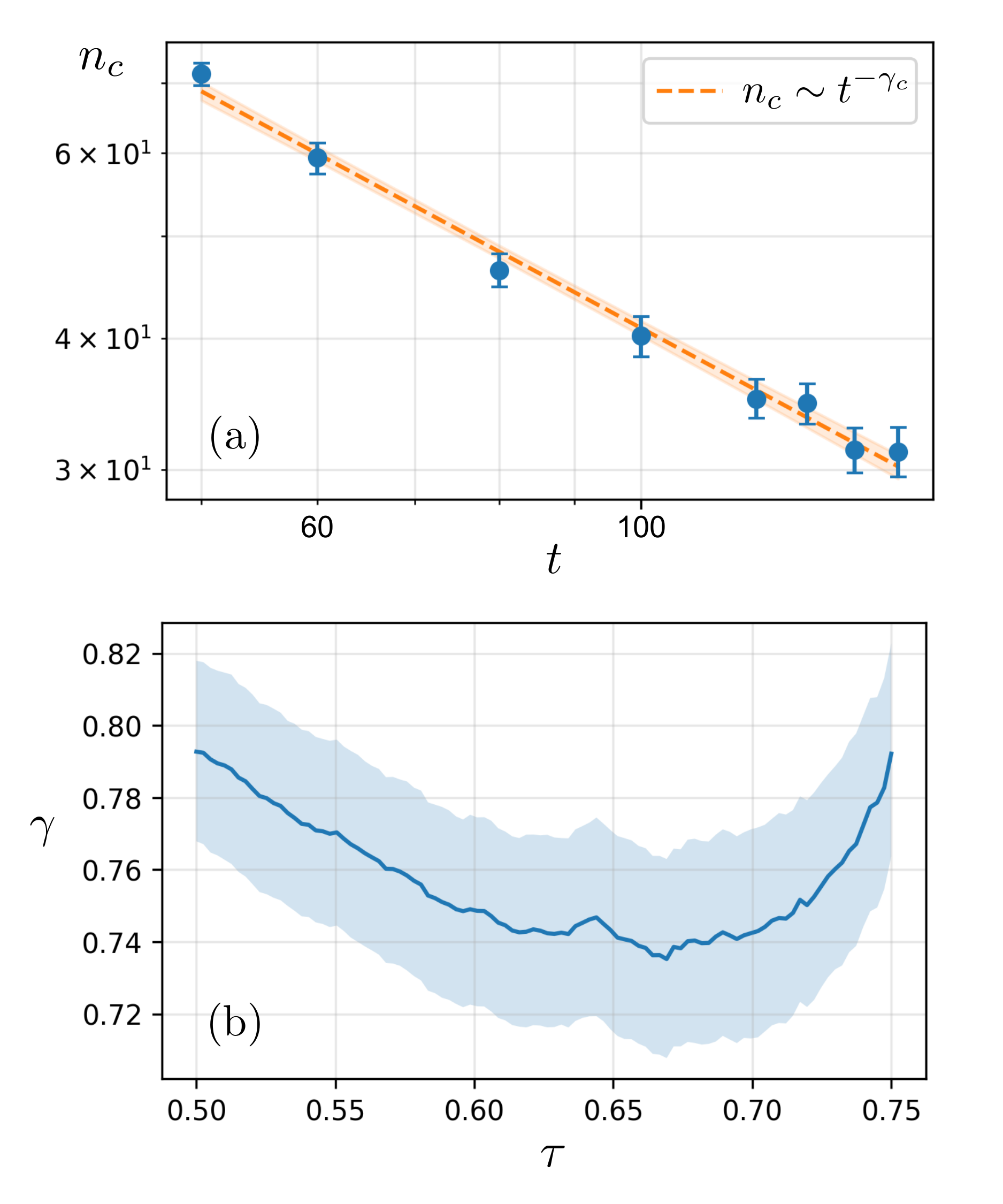}
    \caption{Decay of the sharp-corner population during chiral-domain coarsening. (a) Ensemble-averaged number of detected corners $n_c(t)$ as a function of time on logarithmic axes. The blue symbols show averages over $100$ independent quenches, with error bars denoting $95\%$ bootstrap confidence intervals. The dashed line is a power-law fit, $n_c(t)\sim t^{-\gamma_c}$, giving $\gamma_c\simeq0.75$; the shaded region indicates the corresponding confidence interval. (b) Exponent $\gamma_c$ obtained by repeating the analysis as the corner-detection threshold $\tau$ is varied. The exponent remains close to $0.75$ over a broad threshold range, demonstrating that the algebraic decay is insensitive to the precise detection criterion. The shaded band shows the $95\%$ bootstrap confidence interval. The results in panel (a) use $\tau=0.65$.}
    \label{fig:corner-decay}
\end{figure}

We quantify this evolution by computing the total number of detected corners, $n_c(t)$, for each configuration and averaging over $100$ independent quenches. As shown in Fig.~\ref{fig:corner-decay}(a), the corner population decreases steadily and is well described over the time window studied by
\begin{equation}
n_c(t)\sim t^{-\gamma_c}.
\label{eq:corner-decay}
\end{equation}
A fit over the interval shown gives $\gamma_c\simeq0.75$. The confidence intervals in Fig.~\ref{fig:corner-decay} are obtained by bootstrap resampling entire independent trajectories. Expressing time in integration steps or elapsed LLG time changes the fitted prefactor but not the exponent.

The absolute count depends on which changes of direction qualify as corners. At low thresholds the detector admits weak maxima from residual contour roughness; at high thresholds it misses some visibly sharp turns. Figure~\ref{fig:corner-decay}(b) shows that the fitted exponent varies less than the count over the central range of thresholds and remains close to $0.75$ near the value used in panel (a).

Successive configurations show corners disappearing when small domains collapse or when nearby turns meet and annihilate. The total count reflects both the loss of wall length and the changing abundance of corners on the remaining walls. Section~\ref{sec:coarsening-crossover} separates these contributions and discusses the relationship between the corner population and the changing growth kinetics.

\section{Structure and Stability of Chiral Corners}
\label{sec:corner-physics}

A sharp corner can persist even though line tension tends to smooth a curved interface. To understand how the lattice accommodates such a turn, we first compare the spin and energy distributions at a corner with those on its adjoining arms. We then ask a different question at larger scales: how does the angular dependence of wall tension favor straight segments and, under suitable conditions, a corner between them?

\subsection{Microscopic energetics and wall orientation}
\label{subsec:interface-free-energy}

\begin{figure}[t]
    \centering
    \includegraphics[width=0.99\columnwidth]{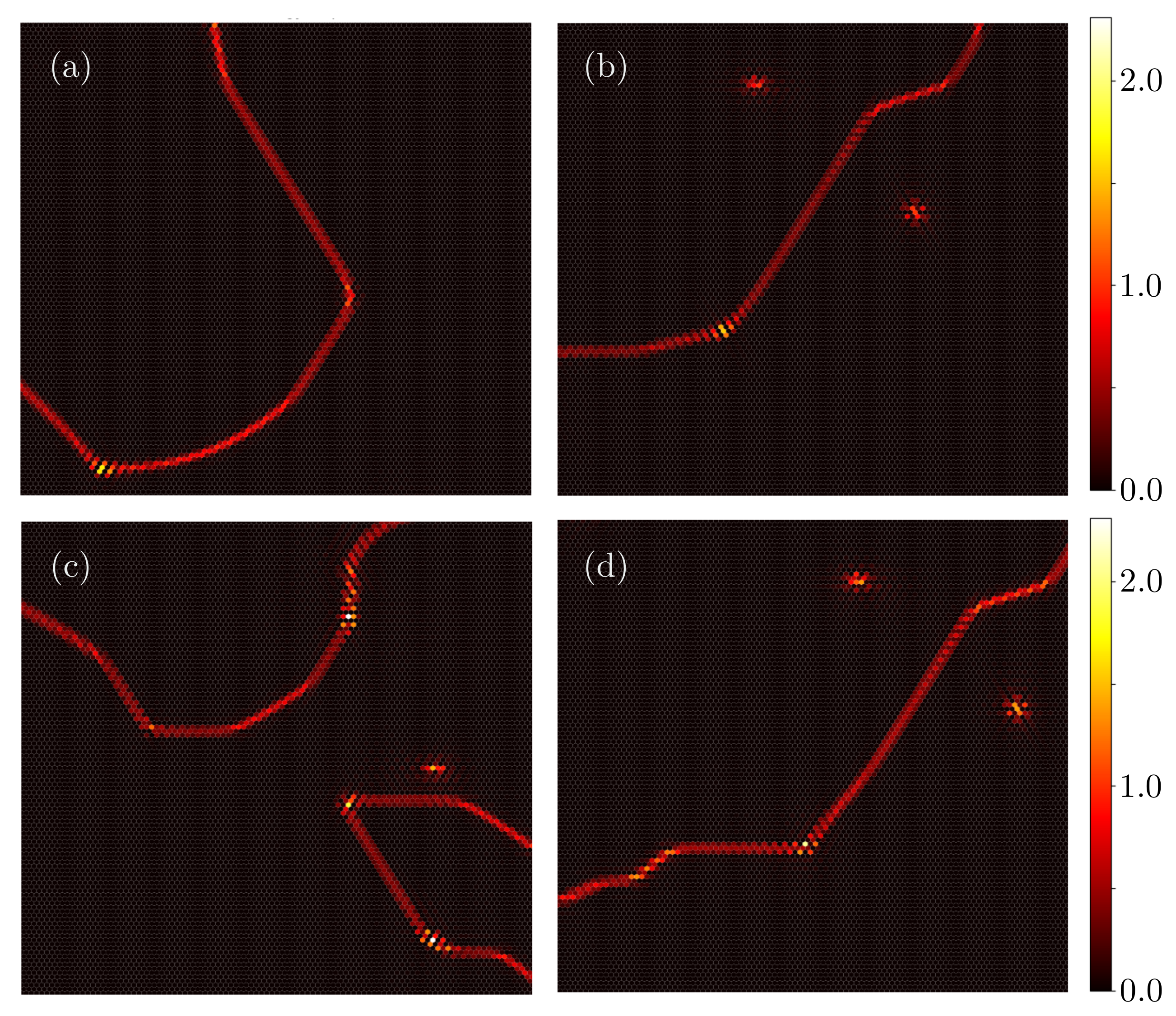}
    \caption{Spatial variation of the local site energy $e_i$ [Eq.~\eqref{eq:corner-site-energy}] in four regions of the coarsening configurations. The bright bands trace chiral domain walls and include straight segments, smoothly curved stretches, and sharp corners. In (a), the turn at middle right is only modestly brighter than the adjoining wall, whereas the lower-left corner shows a stronger local enhancement. The bright spots inside the domains in (b)--(d) are distinct from the enhancements on the walls.}
    \label{fig:corner-energy-wide}
\end{figure}

To examine where energy is concentrated along chiral domain walls, we assign half of each nearest-neighbor bond energy to each of its two sites and one quarter of each diamond-plaquette energy to each of its four sites. The resulting site energy is
\begin{equation}
e_i =
\frac{J}{2}\sum_{j\in\mathrm{nn}(i)}\mathbf{S}_i\cdot\mathbf{S}_j
+\frac{K}{4}\sum_{p\ni i}\mathcal{T}_p ,
\label{eq:corner-site-energy}
\end{equation}
so that $\sum_i e_i=\mathcal{H}$. Figure~\ref{fig:corner-energy-wide} shows the spatial distribution of $e_i$ in four regions of the triangular lattice during coarsening. The panels show straight wall segments, smoothly curved stretches, and sharp corners.

The energy maps in Fig.~\ref{fig:corner-energy-wide} reveal narrow bands of elevated site energy along the chiral domain walls. This contrast with the domain interiors persists even along straight segments, reflecting the spin reconstruction required to connect opposite chiralities. The associated line tension drives walls to shorten, while positive interfacial stiffness favors the straightening of curved segments. In the isotropic limit, bowing a straight wall between fixed endpoints increases its energy in proportion to the added length~\cite{AllenCahn1979,Bray1994}. This geometric energy cost does not require the local site energies along a curved segment to exceed those along a straight one.

Several corners in Fig.~\ref{fig:corner-energy-wide} are brighter than the adjoining wall, but the enhancement is confined to a few sites; other corners show little additional contrast. The isolated bright spots in the domain interiors are $\mathbb{Z}_2$ vortices. Within a chiral domain the tetrahedral spin frame belongs to $\mathrm{SO}(3)$, with $\pi_1[\mathrm{SO}(3)]=\mathbb{Z}_2$~\cite{Kawamura84,Kawamura07}. In panels containing both defects, the local contrast at a corner is comparable to or weaker than that at a vortex core, and can be still more localized. The relevant observation is the absence of an extended region of high energy at the turn, not an equality of integrated defect energies.

\begin{figure}[t]
    \centering
    \includegraphics[width=0.99\columnwidth]{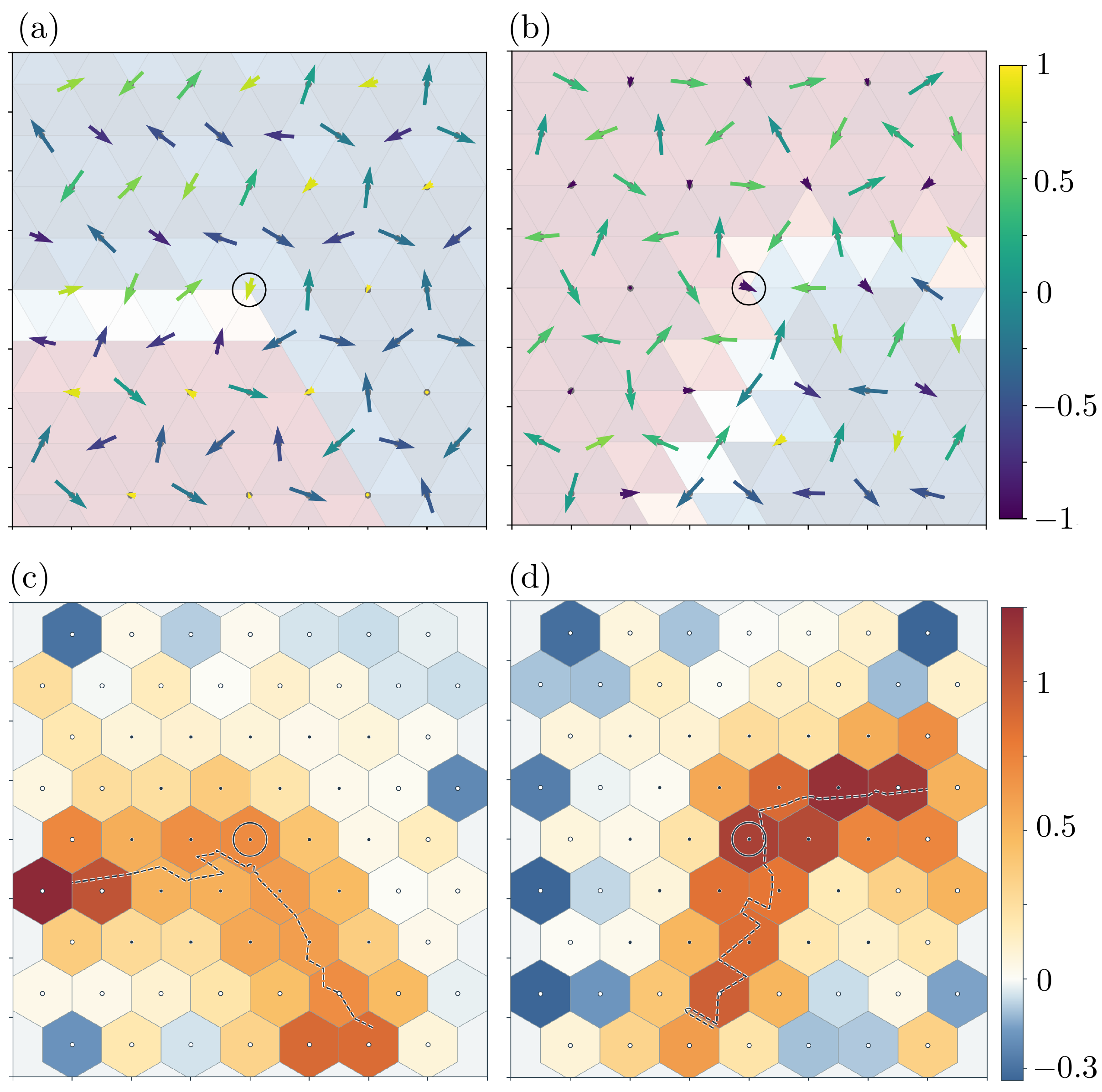}
    \caption{Spin textures and local energy maps for two sharp corners, each shown in an $8a\times8a$ window, where $a$ is the lattice spacing. In (a) and (b), arrows give the in-plane spin projections, arrow colors give $S_i^z$, and the shading of the elementary triangles gives the local scalar chirality. A circle marks a reference site near each corner. Panels (c) and (d) show $\Delta e_i/K=(e_i-e_{\rm tet})/K$ on the corresponding sites, with $e_i$ estimated from the displayed spin textures using Eq.~\eqref{eq:corner-site-energy} at $J=0$. The dashed curves are interpolated $\chi=0$ contours. Filled site markers indicate that all twelve incident diamond plaquettes are included; open markers denote estimates using only the plaquettes contained in the window.}
    \label{fig:corner-spin-energy}
\end{figure}

Figure~\ref{fig:corner-spin-energy} pairs the microscopic spin configurations of two sharp corners with energy maps on the same lattice sites. For these configurations, $J=0$ and $K=1$, and the site energies from Eq.~\eqref{eq:corner-site-energy} are displayed relative to the tetrahedral value, $\Delta e_i=e_i-e_{\rm tet}$, with $e_{\rm tet}=-17/3$. Both the chirality reversal across the wall and the abrupt change in its direction at the corner are accommodated within a few lattice spacings. Neither corner produces an extended high-energy core. In Fig.~\ref{fig:corner-spin-energy}(c), the circled site has the highest energy among sites with complete plaquette neighborhoods, whereas in (d) a site on the nearly horizontal wall segment is more energetic than the circled corner site. These comparisons exclude incomplete neighborhoods at the window edges and characterize the local energy distribution; an integrated corner energy would additionally require subtracting the contributions of matched straight wall segments.

To assess local stability, we minimized the energy in patches centered on the spin structures in Fig.~\ref{fig:corner-spin-energy}, holding the exterior spins fixed. We aligned each mobile spin successively with its local field until its torque vanished to numerical accuracy, then evaluated the Hessian in the tangent planes of the mobile spins. For Fig.~\ref{fig:corner-spin-energy}(a), relaxing $16$ spins lowers the patch energy by about $0.08K$, with a root-mean-square rotation of $2.5^\circ$. The tip remains intact, and the lowest Hessian eigenvalue is positive (about $1.4K$). Freeing all $23$ sites with complete plaquette neighborhoods gives the same qualitative result, with a lowest eigenvalue of about $1.1K$. Thus the corner is a local minimum under both sets of exterior constraints.

For the corner in Fig.~\ref{fig:corner-spin-energy}(b), relaxation after perturbing the core yields a second local minimum with a more recessed tip. With the exterior spins held fixed, the estimated saddle lies about $0.22K$ above the original minimum for $16$ mobile spins and $0.36K$ for $23$. The two calculations support metastability within the prescribed patches; their different barriers are not a measurement of an activation energy for a freely evolving wall. As the adjoining segments move during coarsening, the constraints on the core change, allowing a corner to move or disappear without a topological annihilation event.

\subsection{Anisotropic Ginzburg--Landau description}
\label{subsec:anisotropic-tdgl}

The patch calculations address the stability of a corner core. The adjoining walls raise a related question on a different scale: why do stretches of interface remain straight, even when they do not follow a principal lattice direction? An anisotropic phase-field description distinguishes the directions of lowest tension from the orientations at which a straight wall is stable against small distortions. For sufficiently strong anisotropy, this same description admits a stationary corner between two straight arms~\cite{TaylorCahn1998,EgglestonMcFaddenVoorhees2001,Wheeler2006}.

Let $\sigma(\theta)$ denote the wall energy per unit length, with $\theta$ the wall-normal angle measured from a principal bond direction. Triangular-lattice symmetry permits the leading angular dependence $\sigma(\theta)=\sigma_0+\sigma_6\cos(6\theta)+\cdots$. Appendices~\ref{app:fluctuation-kernel} and \ref{app:domain-wall-expansion} recover this harmonic from the two coupled modes that change the relative amplitudes of the triple-$\mathbf Q$ order. Their eigenvalues are isotropic through order $(ka)^2$, while the lower branch contains a $(ka)^4\cos(6\theta_{\mathbf k})$ contribution [Eq.~\eqref{app:eq:lower-wall-branch}]. For a slowly varying wall projected onto this branch, $\mathbf k$ is normal to the interface, and the angular term favors wall tangents along the three principal bond axes. This calculation supplies a microscopic basis for the sixfold harmonic, but does not determine the full nonlinear wall tension or its anisotropy strength.

At scales larger than the wall core, the classical anisotropic phase-field formulation places the angular coefficient in the squared-gradient energy~\cite{Kobayashi1993,McFaddenEtAl1993,WheelerMcFadden1996,KarmaRappel1998,TschukinEtAl2017}. Retaining the double-well potential $V(\phi)=u(\phi^2-\phi_0^2)^2/4$, we use
\begin{equation}
	\mathcal F_{\rm an}[\phi] ={}\int d^2r\,\biggl[V(\phi) +\frac c2 A^2(\theta)|\boldsymbol{\nabla}\phi|^2 +\frac b2(\nabla^2\phi)^2\biggr],
\label{eq:anisotropic-chiral-gl}
\end{equation}
where $c>0$ is the gradient-energy coefficient. The local wall-normal angle, measured from the $x$ axis along a principal bond direction, is
\begin{equation}
\theta(\mathbf r)
=
\arg\!\left[
\partial_x\phi(\mathbf r)
+i\,\partial_y\phi(\mathbf r)
\right].
\label{eq:wall-normal-angle}
\end{equation}
We choose $A(\theta)=1-\varepsilon\cos[6(\theta-\theta_0)]$, with $0\leq\varepsilon<1$ and $\theta_0=\pi/6$ modulo $\pi/3$, so that the low-tension wall tangents follow the principal bond axes. At $b=0$, planar-wall minimization gives $\sigma(\theta)=\sigma_0A(\theta)$, which explains the square of $A$ in Eq.~\eqref{eq:anisotropic-chiral-gl}. Appendix~\ref{app:phi-only-anisotropy} expresses the same functional directly in terms of derivatives of $\phi$.

The squared-Laplacian term, with $b>0$, regularizes sharp changes of wall direction in strongly anisotropic phase-field models~\cite{Wheeler2006,TorabiEtAl2009}. The ordinary gradient term, balanced against the double-well potential, already gives a planar wall a finite transverse width. The additional term is introduced primarily to suppress arbitrarily short-wavelength distortions along the interface and to give corners a finite rounding scale. It also modifies the transverse profile and the wall tension. A related approach penalizes the integral of squared interface curvature, often called the Willmore energy, and constructs a diffuse-interface functional that recovers this geometric energy in the thin-wall limit~\cite{TorabiEtAl2009,TschukinEtAl2017,PhilippeHenryPlapp2022}. Our squared-Laplacian penalty is a simpler regularization and is not identical to that construction.

Below we retain the leading angular harmonic in the effective tension. For $b>0$, its mean value $\sigma_0$ and anisotropy $\varepsilon$ include the change in the wall profile; they are not determined by the harmonic spin expansion. A separate coarse-graining calculation would be needed to determine these coefficients, as has been done for crystal interfaces in phase-field-crystal theory~\cite{OforiOpokuWarrenVoorhees2018}.

The nonconserved dynamics, $\partial_t\phi=-\Gamma\,\delta\mathcal F_{\rm an}/\delta\phi$, is
\begin{equation}
\begin{aligned}
\frac{\partial\phi}{\partial t}
={}&\Gamma c\,\boldsymbol{\nabla}\cdot
\left[A^2\boldsymbol{\nabla}\phi
+AA'\mathsf R_{\pi/2}\boldsymbol{\nabla}\phi\right]\\
&-\Gamma\left[V'(\phi)+b\nabla^4\phi\right],
\end{aligned}
\label{eq:anisotropic-chiral-tdgl}
\end{equation}
where $\Gamma>0$, $A'=dA/d\theta$, $V'=dV/d\phi$, and $\mathsf R_{\pi/2}$ rotates a vector by $90^\circ$. The $AA'$ term is the usual contribution from varying the orientation-dependent gradient coefficient~\cite{McFaddenEtAl1993,WheelerMcFadden1996}. The gradient flux vanishes where $\boldsymbol{\nabla}\phi=0$.

We now apply the anisotropic free energy to the geometry of a chiral wall. Choose a reference point $\mathbf r_0$ and fixed orthogonal unit vectors $\mathbf t_0$ and $\mathbf n_0$ along a reference tangent and normal. The wall is represented by its transverse displacement $h(x)$,
\begin{equation}
\mathbf r(x)=\mathbf r_0+x\mathbf t_0+h(x)\mathbf n_0,
\label{eq:wall-parametrization}
\end{equation}
where $x$ measures distance along the reference tangent, not arc length along the wall. Let $\bar\theta$ be the normal angle of $\mathbf n_0$ relative to the fixed lattice axis, and choose $\mathbf t_0$ as its counterclockwise $90^\circ$ rotation. The reference frame remains fixed as the wall turns; $h$ specifies the interface position rather than the magnitude of the chiral order parameter. The local normal and curvature follow from the first and second derivatives of $h$, respectively, as detailed in Appendix~\ref{app:interface-geometry}.

Integrating across the transverse wall profile gives the effective interfacial energy
\begin{equation}
\mathcal F_{\rm int}
=\int ds\left[\sigma(\theta)+\frac{\mathcal B}{2}\kappa^2\right],
\label{eq:regularized-line-energy}
\end{equation}
used in regularized-interface descriptions~\cite{Spencer2004,Wheeler2006,TorabiEtAl2009,PhilippeHenryPlapp2022}. Here $ds$ is the wall-length element, $\sigma(\theta)$ is the line tension, and $\kappa=d\theta/ds$ measures the change of normal direction along the wall. The coefficient $\mathcal B>0$ penalizes rapid turning and supplies a finite rounding scale for corners. Its fixed-profile connection to the squared-Laplacian term in Eq.~\eqref{eq:anisotropic-chiral-gl} is given in Appendix~\ref{app:continuum-bends}.

A small distortion $h(x)$ changes both the length and the orientation of a straight wall. The added length contributes its original tension $\sigma(\bar\theta)$ to the quadratic cost, while the rotation of the normal contributes the angular derivative $\sigma''(\bar\theta)$. Their sum is the standard interfacial stiffness~\cite{McFaddenEtAl1993,TaylorCahn1998,EgglestonMcFaddenVoorhees2001},
\begin{equation}
\widetilde{\sigma}(\theta)
=\sigma(\theta)+\frac{d^2\sigma(\theta)}{d\theta^2}.
\label{eq:interfacial-stiffness}
\end{equation}
For fixed endpoints, the term linear in the displacement gradient integrates to zero. To quadratic order, Eq.~\eqref{eq:regularized-line-energy} therefore becomes
\begin{equation}
	\Delta\mathcal F_{\rm int}\simeq\frac12\int dx\,\bigl[ \widetilde{\sigma}(\bar\theta)(\partial_xh)^2 +\mathcal B(\partial_x^2h)^2\bigr].
\label{eq:wall-distortion-energy}
\end{equation}
Positive stiffness favors straight segments even away from preferred lattice axes, whereas $\mathcal B$ penalizes spatial variation of their direction. For smoothly curved walls, the isotropic Allen--Cahn relation in Eq.~\eqref{eq:iso-allen-cahn} generalizes by replacing the constant mobility $M$ with $M(\theta)$ and the tension $\sigma$ with the interfacial stiffness $\widetilde{\sigma}(\theta)$. The resulting curvature-driven velocity is $v_n=-M(\theta)\widetilde{\sigma}(\theta)\kappa$~\cite{AllenCahn1979,Bray1994}. A characteristic positive value of this mobility--stiffness product on stable segments, together with geometrical factors, sets the coarsening coefficient $D$ in Eq.~\eqref{eq:allen-cahn-growth-rate}.

For the sixfold tension, $\widetilde{\sigma}=\sigma_0[1+35\varepsilon\cos6(\theta-\theta_0)]$. At $\varepsilon_c=1/35$, the stiffness first vanishes at the high-tension normal $\theta_{\rm h}=\theta_0+\pi/6$~\cite{TaylorCahn1998,EgglestonMcFaddenVoorhees2001,TschukinEtAl2017,YuanEtAl2014}. Above this threshold, a wall at that mean orientation lowers its tension energy by developing tilted segments, while the curvature penalty regularizes their junctions. This is the faceting threshold of the single-harmonic continuum model, not a microscopic criterion for lattice-pinned corners. The general angular criterion is given in Appendix~\ref{app:interface-geometry}.

To describe a corner joining two straight arms, we use the wall slope $m(x)=\partial_xh$ as the field variable. In the small-slope limit, Eq.~\eqref{eq:regularized-line-energy} becomes
\begin{equation}
\mathcal F_{\rm int}[m]\simeq
\int dx\left[g(m)
+\frac{\mathcal B}{2}(\partial_xm)^2\right],
\label{eq:wall-height-functional}
\end{equation}
where $g(m)=\sqrt{1+m^2}\,\sigma(\bar\theta-\arctan m)$ is the tension energy per unit projected length. Its two factors account for the additional length and changed orientation of a tilted segment, respectively. The derivative term penalizes spatial changes of slope and therefore controls how the wall turns between its arms. 

Choosing the reference normal $\bar\theta=\theta_{\rm h}$ makes $g(m)$ even by reflection symmetry. Just above $\varepsilon_c$, the negative stiffness destabilizes the zero-slope state, while the leading positive quartic term produces two degenerate minima at $m=\pm m_\star$. Expanding about this reference orientation and subtracting the common energy of the straight arms gives
\begin{equation}
\mathcal F_{\rm c}[m]
=\int dx\left[
\frac{\mathcal B}{2}(\partial_xm)^2
+\frac{u_m}{4}(m^2-m_\star^2)^2
\right],
\label{eq:corner-slope-functional}
\end{equation}
where $m_\star=\sqrt{r_m/u_m}$, $r_m=-\widetilde{\sigma}(\theta_{\rm h})=\sigma_0(35\varepsilon-1)>0$, and $u_m=\sigma_0(455\varepsilon-1)/2>0$. A stationary corner connects the two minima of this slope energy; it is not another reversal of the bulk chirality. Taking $\mathbf r_0$ at the tip, with $x=0$ and $h(0)=0$, minimization gives~\cite{Spencer2004,Wheeler2006,TorabiEtAl2009}
\begin{equation}
\begin{aligned}
m(x)&=\pm m_\star\tanh(x/\ell_{\rm b}),\\
h(x)&=\pm m_\star\ell_{\rm b}\ln\cosh(x/\ell_{\rm b}),
\end{aligned}
\label{eq:bend-profile}
\end{equation}
with $\ell_{\rm b}=\sqrt{2\mathcal B/r_m}$. The signs describe opposite turns. Integrating the slope and using Eq.~\eqref{eq:wall-parametrization} gives two straight arms whose directions differ by $2\arctan m_\star$, joined by a corner with rounding length $\ell_{\rm b}$.

Viewed on scales larger than $\ell_{\rm b}$, this profile has two straight arms meeting at a sharp corner. The rounding length along the wall is distinct from the thickness of the chirality reversal across it; a controlled thin-wall reduction requires the latter to be smaller~\cite{Philippe2021}. The profile explains how anisotropic tension can select the arms and concentrate the turn between them. It does not pin the tip to a lattice site: translating the entire profile costs no energy. The microscopic evidence for a local minimum instead comes from the constrained spin calculations in Sec.~\ref{subsec:interface-free-energy}.

\section{Domain-Wall Morphology and the Coarsening Crossover}
\label{sec:coarsening-crossover}

The sharp corners in Fig.~\ref{fig:chiral-domain-evolution} often join nearly straight wall segments. Along the interior of such a segment there is little curvature to drive local motion, yet the segment can shorten when one of its endpoints moves. Consider a protrusion bounded by two straight arms. If its tip retracts toward the line joining the remote ends of the arms, both arms shorten, even if they remain straight throughout the motion. The reduction in energy comes primarily from the loss of wall length; it does not require the corner itself to carry a large excess energy. Nor does the local stability found in Sec.~\ref{subsec:interface-free-energy} preclude this motion. A corner that retains its shape with the surrounding spins held fixed can change position as the adjoining walls evolve.

The quarter-filled itinerant magnet provides a useful comparison. Its chiral domains are more strongly polygonal and exhibit approximately linear growth~\cite{fan24}; in related itinerant models the preferred wall orientations depend on the electron filling~\cite{Ozawa2017DomainWalls}. Here, sharp corners coexist with appreciably curved walls. Rather than assuming a linear-growth regime, we ask how these two features contribute to the loss of wall length.

\subsection{Wall shortening by corner rearrangements}
\label{subsec:corner-shortening}

Let $\Lambda_{\rm w}(t)$ be the total length of the chiral walls in a fixed area $\mathcal A$, counting each wall once. In a statistically self-similar two-dimensional pattern, a typical domain occupies an area of order $L^2$ and has perimeter of order $L$. There are of order $\mathcal A/L^2$ such domains, so that $\Lambda_{\rm w}/\mathcal A\simeq c_{\rm w}/L$, with $c_{\rm w}$ a dimensionless shape factor. Taking $c_{\rm w}$ as approximately constant in the scaling window of Fig.~\ref{fig:chiral-correlation}, the growth rate is proportional to the rate of wall loss:
\begin{equation}
\dot L \simeq \frac{L^2}{c_{\rm w}}
\left(-\frac{1}{\mathcal A}\frac{d\Lambda_{\rm w}}{dt}\right).
\label{eq:wall-shortening-growth}
\end{equation}
Viewed on scales larger than the corner cores, a wall consists of smooth arcs joined at sharp turns. Its length can change through normal motion along the arcs and through displacement of their endpoints. To see the latter explicitly, follow the wall in one direction and let $\mathbf t_-$ and $\mathbf t_+$ be the unit tangents immediately before and after a corner moving with velocity $\mathbf v_c$. Displacing their shared endpoint changes the length of the incoming arm at rate $\mathbf t_-\cdot\mathbf v_c$ and that of the outgoing arm at rate $-\mathbf t_+\cdot\mathbf v_c$. The net rate of length removal at the corner is therefore $q_c=(\mathbf t_+-\mathbf t_-)\cdot\mathbf v_c$. It vanishes for a smooth join and is positive for a retracting tip. Adding this endpoint term to the length change along the arcs is a geometrical identity for a piecewise smooth wall; it does not assume that the corner and adjoining spins move independently.

Summing the endpoint contribution $q_c$ over all corners gives $\rho_c\langle q_c\rangle$, the rate of wall shortening due to corner motion per unit area. Here $\rho_c=n_c/\mathcal A$, and the average includes stationary as well as moving corners. This rate is not directly determined by the instantaneous corner count. A retracting protrusion, for example, can lose wall length while its tip remains identifiable as a corner. The length removed by motion of the tip is $\int q_c\,dt$ over the course of the retraction. Since $q_c$ is signed, this integral measures the net shortening of the two adjoining arms: any length gained by one offsets length lost by the other.

To connect this geometrical description to the measured corner count, we assume that most of the net shortening attributable to corner motion accumulates during rearrangements that ultimately remove corners. Consider a time interval long compared with a typical retraction but short compared with the evolution of the domain pattern. If corner creation is infrequent, the decrease in $\rho_c$ over this interval counts the corners removed per unit area. The corresponding wall length lost per unit area is then this decrease multiplied by the mean net length removed per corner, denoted by $\ell_c>0$. In rate form,
\begin{equation}
-\frac{1}{\mathcal A}
\left(\frac{d\Lambda_{\rm w}}{dt}\right)_{\!c}
=\rho_c\langle q_c\rangle
\simeq \ell_c(-\dot\rho_c).
\label{eq:corner-loss-closure}
\end{equation}
The equality expresses the geometrical contribution of moving corners; the approximation relates that motion to corner loss after averaging over many rearrangements. The length $\ell_c$ characterizes the shortening of the adjoining arms, not the size of the spin core. We treat it as approximately constant, so that the time dependence of the corner contribution comes primarily from how often corners disappear rather than from a systematic change in the length removed per corner.

The growth scale associated with this mechanism can be estimated by setting aside, for the moment, shortening along curved wall segments. Equations~\eqref{eq:wall-shortening-growth} and \eqref{eq:corner-loss-closure} then give $d(1/L)/dt\simeq(\ell_c/c_{\rm w})\,d\rho_c/dt$. When the density-dependent term dominates the integration constant, this gives $L\simeq c_{\rm w}/(\ell_c\rho_c)\sim t^{\gamma_c}$. The early growth exponent of about $0.73$ in Fig.~\ref{fig:domain-growth-law} is close to the corner-decay exponent of about $0.75$ in Fig.~\ref{fig:corner-decay}. This comparison is consistent with an appreciable contribution from corner motion, but does not imply a regime of purely corner-driven growth: curved segments are already present and can shorten during the same interval.

\subsection{Recovery of curvature-driven growth}
\label{subsec:coarsening-crossover-law}

Along a smooth part of a wall, the curvature-driven normal velocity of Sec.~\ref{subsec:anisotropic-tdgl} is $v_n=-M(\theta)\widetilde{\sigma}(\theta)\kappa$. The corresponding rate of length loss along the arc, excluding its endpoint motion, is $-\int\kappa v_n\,ds=\int M(\theta)\widetilde{\sigma}(\theta)\kappa^2\,ds$. Convex and concave arcs therefore both shorten, whereas a straight arm contributes no shortening through its interior. When the wall length per unit area scales as $1/L$ and the typical smooth curvature as $1/L$, Eq.~\eqref{eq:wall-shortening-growth} gives a contribution of order $D/L$, as in Eq.~\eqref{eq:allen-cahn-growth-rate}. The coefficient $D$ is constant if the statistics of the rescaled curvature $L\kappa$ and the wall orientation are stationary. During the crossover we write this coefficient as $D_{\rm arm}(t)$ to allow for changes in the relative abundance of straight and curved segments. Combining the two sources of wall shortening then gives
\begin{equation}
\dot L \simeq \frac{D_{\rm arm}(t)}{L}
+\frac{\ell_c}{c_{\rm w}}L^2(-\dot\rho_c).
\label{eq:corner-crossover-rate}
\end{equation}

For motion along the smooth walls, the relevant density is the number of corners per unit wall length, $n_c/\Lambda_{\rm w}\simeq\rho_c L/c_{\rm w}$. This ratio distinguishes losing corners simply because there is less wall from losing corners on the walls that survive. If $L$ approaches square-root growth while $\rho_c$ continues to decay faster than $t^{-1/2}$, the corners become increasingly far apart along the walls. In this dilute limit, let $\ell_s$ denote the effective length adjacent to a corner that contributes less curvature-driven shortening than a typical late-time wall. To first order in the affected fraction of wall length,
\begin{equation}
D_{\rm arm}(t)\simeq D_\infty
\left(1-\ell_s\frac{n_c}{\Lambda_{\rm w}}\right),
\label{eq:corner-arm-deficit}
\end{equation}
where $D_\infty$ is the late-time coarsening coefficient. This approximation requires $\ell_s n_c/\Lambda_{\rm w}\ll1$. It describes an average over corner geometries, not a requirement that each corner bound straight arms. In particular, $\ell_s$ and $\ell_c$ measure different lengths: an extended straight arm can make little contribution to the curvature integral even when removal of its corner changes the perimeter only slightly.

The two effects enter with opposite signs. To see their relative size, take the leading Allen--Cahn result $L^2\simeq2D_\infty t$ and use it only in the corrections to the growth rate. With $-\dot\rho_c\simeq\gamma_c\rho_c/t$, Eqs.~\eqref{eq:corner-crossover-rate} and \eqref{eq:corner-arm-deficit} give, to first order,
\begin{equation}
L\dot L\simeq D_\infty
\left[1-(\ell_s-2\gamma_c \ell_c)\frac{\rho_c L}{c_{\rm w}}\right].
\label{eq:corner-crossover-correction}
\end{equation}
If the observed corner-decay law persists in this regime, the correction falls as $t^{-(\gamma_c-1/2)}$, approximately $t^{-1/4}$. For $\ell_s>2\gamma_c \ell_c$, the reduced shortening along straight arms outweighs the perimeter removed by corner rearrangements. In this case $L\dot L$ increases toward $D_\infty$: integration gives $L^2/(2D_\infty t)$ approaching unity from below, so that $L/\sqrt{t}$ increases and $\alpha_{\rm eff}$ approaches $1/2$ from above. The opposite inequality reverses the sign of the leading correction. A positive corner-shortening term added to an otherwise unchanged Allen--Cahn rate would thus miss the effect of the straight arms on the direction of approach.

The direct shortening at a retracting tip and the reduced curvature of its adjoining arms thus have competing effects. Their relative weight matters even for the sign of the late-time correction. The data establish a decreasing effective growth exponent and an algebraic decline in the corner count. Equation~\eqref{eq:corner-crossover-correction} gives a condition under which these trends accompany an approach to $1/2$ from above; neither $\ell_c$ nor $\ell_s$ has been determined independently.

\section{Conclusion and Outlook}
\label{sec:conclusion}

We studied the phase ordering of an emergent chiral order parameter in a classical triangular-lattice magnet with four-spin exchange. After a quench from a disordered state, local tetrahedral spin correlations develop and domains of opposite scalar chirality form and grow. The characteristic domain size $L(t)$, extracted from the spatial correlations of the chirality, reveals a crossover: the effective growth exponent is initially larger than $1/2$ and approaches the Allen--Cahn value at late times. The chiral correlation functions nevertheless collapse when distances are rescaled by $L(t)$, showing that the domain pattern exhibits dynamical scaling even while the growth exponent changes.

The chiral domain walls contain nearly straight segments as well as smooth arcs, with sharp corners at which the wall turns within a few lattice spacings. Contour-based analysis shows that the corner density decays algebraically. The spin configurations and local energy maps show that sharp turns can be accommodated without an extended region of elevated energy, and constrained relaxations find locally stable cores in representative cases. At larger scales, the anisotropic Ginzburg--Landau description shows how orientation-dependent wall tension can favor straight segments and, for sufficiently strong anisotropy, support a stationary corner profile. The kinetic analysis distinguishes wall shortening by corner motion from curvature-driven shortening along smooth segments. Their competing contributions provide a phenomenological explanation for how the effective exponent can approach $1/2$ from above.

A quantitative theory must predict both the crossover in $L(t)$ and the power-law decay of the corner density. The present description uses the measured corner decay as an input; it does not predict how often corners disappear or how much wall length their motion removes. One test would be to compare the microscopic spin dynamics with time-dependent Ginzburg--Landau simulations based on the anisotropic free energy, with the interfacial stiffness and mobility determined independently from the spin model. Such a comparison would test how much of the crossover follows from anisotropic wall energetics and local scalar relaxation alone.

The triangular-lattice $s$--$d$ model offers a complementary test. At quarter filling, stronger orientational locking of the walls accompanies nearly linear growth of the chiral domains~\cite{fan24}. Extending the comparison to three-quarter filling, where the preferred wall orientations can differ~\cite{Ozawa2017DomainWalls}, would help distinguish the influence of anisotropy from that of corner mobility and the rate at which corners disappear. A common quantitative description of corner statistics and domain growth across these models remains an open problem.

More broadly, the symmetry of an emergent order parameter and its conservation properties need not determine its effective dynamics. A related distinction already appears in equilibrium: although the chiral transition of the four-spin model breaks a $\mathbb{Z}_2$ symmetry, its reported specific-heat scaling differs from that of the two-dimensional Ising model, even though several exponent ratios are close to their Ising values~\cite{momoi97}. From the dynamical standpoint, projecting the microscopic spin dynamics onto the scalar chirality using the Mori--Zwanzig formalism can generate memory and dissipation that is nonlocal in time~\cite{Zwanzig1961,Mori1965,Zwanzig2001}. The open question is whether the omitted spin modes relax rapidly enough to justify a local-in-time scalar description, or whether their relaxation leaves a measurable imprint on the growth law and the dynamics of domain walls.

\begin{acknowledgments}
This work was supported in part by the U.S. Department of Energy, Basic Energy Sciences, under Contract No. DE-SC0026087. C.W., A.R., and G.W.C. acknowledge support from Research Computing at the University of Virginia. V.Y.O. and H.Y.K. acknowledge partial support from the São Paulo Research Foundation (FAPESP), Brazil, under Grant Nos. 2024/10263-3 and 2025/03683-9, and from the National Council for Scientific and Technological Development (CNPq), Brazil, under Grant No. 300724/2025-0. K.S. acknowledges support from JSPS KAKENHI Grant No. JP21J20812.
\end{acknowledgments}

\appendix

\section{Quadratic fluctuation kernel about the tetrahedral state}
\label{app:fluctuation-kernel}

In this Appendix, we derive the quadratic energy kernel for fluctuations about the four-sublattice tetrahedral state.  We take the primitive vectors of the triangular lattice to be
\begin{equation}
\mathbf a_1=a(1,0),
\qquad
\mathbf a_2=a\left(\frac{1}{2},\frac{\sqrt{3}}{2}\right),
\label{app:eq:primitive-vectors}
\end{equation}
and use a magnetic unit cell generated by $2\mathbf a_1$ and $2\mathbf a_2$.  Its four basis positions are
$\mathbf r_1=\mathbf 0$, $\mathbf r_2=\mathbf a_1$, $\mathbf r_3=\mathbf a_2$, and $\mathbf r_4=\mathbf a_1+\mathbf a_2$.  A convenient reference tetrahedral configuration is
\begin{equation}
\begin{aligned}
\mathbf S_1^{(0)}&=\frac{1}{\sqrt{3}}(1,1,1),
&\qquad
\mathbf S_2^{(0)}&=\frac{1}{\sqrt{3}}(-1,1,-1),\\
\mathbf S_3^{(0)}&=\frac{1}{\sqrt{3}}(1,-1,-1),
&\qquad
\mathbf S_4^{(0)}&=\frac{1}{\sqrt{3}}(-1,-1,1).
\end{aligned}
\label{app:eq:tetrahedral-reference}
\end{equation}
Equivalently, for a site $\mathbf r=n\mathbf a_1+m\mathbf a_2$,
\begin{equation}
\mathbf S_{n,m}^{(0)}
=
\frac{1}{\sqrt{3}}
\left[(-1)^n,(-1)^m,(-1)^{n+m}\right].
\label{app:eq:tetrahedral-sign-form}
\end{equation}

For each sublattice, we introduce two unit vectors $\mathbf e_{\mu 1}$ and $\mathbf e_{\mu 2}$ perpendicular to $\mathbf S_\mu^{(0)}$.  Writing $\mathbf S_\mu^{(0)}=(\eta_{\mu 1},\eta_{\mu 2},\eta_{\mu 3})/\sqrt{3}$, with $\eta_{\mu 3}=\eta_{\mu 1}\eta_{\mu 2}$, we choose
\begin{equation}
\mathbf e_{\mu 1}
=\frac{1}{\sqrt{2}}(\eta_{\mu 2},-\eta_{\mu 1},0),
\qquad
\mathbf e_{\mu 2}
=\frac{1}{\sqrt{6}}(\eta_{\mu 2},\eta_{\mu 1},-2).
\label{app:eq:local-frame}
\end{equation}
Small fluctuations are then represented by the two-component field $\boldsymbol{\pi}_{\mathbf R\mu}=(\pi_{\mathbf R\mu 1},\pi_{\mathbf R\mu 2})$ through
\begin{equation}
\mathbf S_{\mathbf R\mu}
=
\left(1-\frac{\boldsymbol{\pi}_{\mathbf R\mu}^{2}}{2}\right)
\mathbf S_\mu^{(0)}
+\sum_{a=1}^{2}\pi_{\mathbf R\mu a}\mathbf e_{\mu a}
+O(\pi^3).
\label{app:eq:constrained-spin-expansion}
\end{equation}
The term quadratic in $\boldsymbol{\pi}$ is required by the unit-length constraint and is essential for recovering the rotational Goldstone modes.

For completeness, consider an individual interaction energy $E_\ell$ involving a set of spins.  Let
$\mathbf g_i^{(\ell)}=\partial E_\ell/\partial\mathbf S_i$ and
$\mathsf H_{ij}^{(\ell)}=\partial^2E_\ell/(\partial\mathbf S_i\partial\mathbf S_j)$.  Its contribution to the constrained transverse Hessian is
\begin{equation}
\mathcal K_{ia,jb}^{(\ell)}
=
\mathbf e_{ia}\cdot\mathsf H_{ij}^{(\ell)}\mathbf e_{jb}
-\delta_{ij}\delta_{ab}\,
\mathbf S_i^{(0)}\cdot\mathbf g_i^{(\ell)},
\label{app:eq:constrained-hessian}
\end{equation}
evaluated in the tetrahedral state.  For example, the derivative of the four-spin energy of a plaquette $(1,2,3,4)$ with respect to its first spin is
\begin{equation}
\begin{split}
\frac{\partial\mathcal T_p}{\partial\mathbf S_1}
={}&\mathbf S_2+\mathbf S_3+\mathbf S_4
+\mathbf S_2(\mathbf S_3\cdot\mathbf S_4)
+\mathbf S_4(\mathbf S_2\cdot\mathbf S_3)\\
&-\mathbf S_3(\mathbf S_2\cdot\mathbf S_4),
\end{split}
\label{app:eq:ring-gradient}
\end{equation}
with the remaining derivatives obtained by permutation.  Differentiating Eq.~\eqref{app:eq:ring-gradient}, projecting with Eq.~\eqref{app:eq:constrained-hessian}, and summing all bonds and all three orientations of the diamond plaquette gives the kernel below.

We use the Fourier convention
\begin{equation}
\boldsymbol{\pi}_{\mathbf R\mu}
=\frac{1}{\sqrt{N_c}}
\sum_{\mathbf k}
e^{i\mathbf k\cdot(\mathbf R+\mathbf r_\mu)}
\boldsymbol{\pi}_\mu(\mathbf k),
\label{app:eq:fourier-convention}
\end{equation}
where $N_c=N/4$ is the number of magnetic unit cells and $\mathbf k$ lies in the reduced Brillouin zone.  The quadratic energy takes the form
\begin{equation}
\mathcal H^{(2)}
=\frac{1}{2}\sum_{\mathbf k}
\boldsymbol{\Pi}^{\dagger}(\mathbf k)
\mathcal K(\mathbf k)
\boldsymbol{\Pi}(\mathbf k),
\qquad
\boldsymbol{\Pi}
=
\begin{pmatrix}
\boldsymbol{\pi}_1\\
\boldsymbol{\pi}_2\\
\boldsymbol{\pi}_3\\
\boldsymbol{\pi}_4
\end{pmatrix}.
\label{app:eq:quadratic-energy}
\end{equation}
In the local frames of Eq.~\eqref{app:eq:local-frame}, the $8\times8$ kernel can be written compactly as a $4\times4$ matrix of $2\times2$ blocks,
\begin{equation}
\mathcal K(\mathbf k)
=
\begin{pmatrix}
\mathsf D&\mathsf X&\mathsf Y&\mathsf Z\\
\mathsf X&\mathsf D&\mathsf Z&\mathsf Y\\
\mathsf Y&\mathsf Z&\mathsf D&\mathsf X\\
\mathsf Z&\mathsf Y&\mathsf X&\mathsf D
\end{pmatrix},
\qquad
\mathsf D=\left(2J+\frac{32K}{3}\right)I_2.
\label{app:eq:full-kernel}
\end{equation}
To specify the off-diagonal blocks, define
\begin{align}
c_1&=\cos(\mathbf k\cdot\mathbf a_1),
&\bar c_1&=\cos[\mathbf k\cdot(2\mathbf a_2-\mathbf a_1)],\nonumber\\
c_2&=\cos(\mathbf k\cdot\mathbf a_2),
&\bar c_2&=\cos[\mathbf k\cdot(2\mathbf a_1-\mathbf a_2)],\nonumber\\
c_3&=\cos[\mathbf k\cdot(\mathbf a_1-\mathbf a_2)],
&\bar c_3&=\cos[\mathbf k\cdot(\mathbf a_1+\mathbf a_2)].
\label{app:eq:structure-factors}
\end{align}
Then
\begin{align}
\mathsf X&=2c_1(J\mathsf A_1+K\mathsf B_1)+2K\bar c_1\mathsf C_1,\nonumber\\
\mathsf Y&=2c_2(J\mathsf A_2+K\mathsf B_2)+2K\bar c_2\mathsf C_2,\nonumber\\
\mathsf Z&=2c_3(J\mathsf A_3+K\mathsf B_3)+2K\bar c_3\mathsf C_3,
\label{app:eq:offdiagonal-blocks}
\end{align}
where
\begin{align}
\mathsf A_1&=
\begin{pmatrix}0&1/\sqrt{3}\\1/\sqrt{3}&2/3\end{pmatrix},
&
\mathsf A_2&=
\begin{pmatrix}0&-1/\sqrt{3}\\-1/\sqrt{3}&2/3\end{pmatrix},
\nonumber\\[-2pt]
\mathsf A_3&=
\begin{pmatrix}-1&0\\0&1/3\end{pmatrix},
\label{app:eq:A-matrices}
\end{align}
\begin{align}
\mathsf B_1&=
\begin{pmatrix}-2/3&10/(3\sqrt{3})\\10/(3\sqrt{3})&14/9\end{pmatrix},
\nonumber\\[-2pt]
\mathsf B_2&=
\begin{pmatrix}-2/3&-10/(3\sqrt{3})\\-10/(3\sqrt{3})&14/9\end{pmatrix},
\nonumber\\[-2pt]
\mathsf B_3&=
\begin{pmatrix}-8/3&0\\0&16/9\end{pmatrix},
\label{app:eq:B-matrices}
\end{align}
and
\begin{align}
\mathsf C_1&=
\begin{pmatrix}-2/3&2/(3\sqrt{3})\\2/(3\sqrt{3})&-2/9\end{pmatrix},
\nonumber\\[-2pt]
\mathsf C_2&=
\begin{pmatrix}-2/3&-2/(3\sqrt{3})\\-2/(3\sqrt{3})&-2/9\end{pmatrix},
\nonumber\\[-2pt]
\mathsf C_3&=
\begin{pmatrix}0&0\\0&8/9\end{pmatrix}.
\label{app:eq:C-matrices}
\end{align}

The repeated block structure in Eq.~\eqref{app:eq:full-kernel} allows an exact decomposition into four two-dimensional sectors.  Introducing the normalized sublattice vectors
\begin{equation}
\mathbf v_{s_1s_2}
=\frac{1}{2}(1,s_1,s_2,s_1s_2)^{\mathsf T},
\qquad s_1,s_2=\pm1,
\label{app:eq:parity-vectors}
\end{equation}
the kernel in each sector is
\begin{equation}
\mathcal K_{s_1s_2}(\mathbf k)
=\mathsf D+s_1\mathsf X+s_2\mathsf Y+s_1s_2\mathsf Z.
\label{app:eq:sector-kernel}
\end{equation}
At the ordering wave vector, which is $\mathbf k=0$ in the reduced Brillouin zone, the spectrum is
\begin{equation}
\operatorname{spec}\mathcal K(0)
=
\left\{
0^{(3)},
\left(\frac{32K}{3}\right)^{(2)},
\left[\frac{16(J+4K)}{3}\right]^{(3)}
\right\}.
\label{app:eq:k0-spectrum}
\end{equation}
The three zero eigenvalues are the Goldstone modes generated by global rotations of the tetrahedral spin configuration.  The doubly degenerate eigenvalue $32K/3$ belongs to the $(s_1,s_2)=(-1,-1)$ sector, for which
\begin{equation}
\mathcal K_{--}(0)=\frac{32K}{3}I_2.
\label{app:eq:wall-doublet-mass}
\end{equation}
This doublet describes relative distortions of the three components of the triple-$\mathbf Q$ state. Replacing the equal amplitudes by $1+\rho_\nu$, with $\sum_\nu\rho_\nu=0$ at linear order, gives a tangent fluctuation proportional to $(-1)^{n+m}$ in the local frames of Eq.~\eqref{app:eq:local-frame}. The two independent relative amplitudes therefore span the $(-1,-1)$ doublet. Appendix~\ref{app:domain-wall-expansion} uses this linear sector to analyze the orientational contribution to the wall energy; a finite-amplitude wall can also excite other spin modes. The projector onto the relative-amplitude sector is
\begin{equation}
P_{\rm w}
=
\mathbf v_{--}\mathbf v_{--}^{\mathsf T}\otimes I_2,
\qquad
\mathbf v_{--}=\frac{1}{2}(1,-1,-1,1)^{\mathsf T}.
\label{app:eq:wall-projector}
\end{equation}

\section{Wall-mode expansion and interfacial reduction}
\label{app:domain-wall-expansion}

\subsection{Sixfold anisotropy of the wall tension}

We next derive the long-wavelength dispersion of the wall-forming doublet and relate it to the orientational dependence of a chiral domain wall.  Projecting Eq.~\eqref{app:eq:full-kernel} with Eq.~\eqref{app:eq:wall-projector} gives the exact $2\times2$ kernel
\begin{equation}
\mathcal K_{\rm w}(\mathbf k)
=
\mathsf D-\mathsf X-\mathsf Y+\mathsf Z.
\label{app:eq:exact-wall-kernel}
\end{equation}
Let $\mathbf k=k(\cos\theta,\sin\theta)$ and write $p=ka$.  Expanding Eq.~\eqref{app:eq:exact-wall-kernel} about $p=0$ gives
\begin{equation}
\begin{aligned}
\mathcal K_{\rm w}(k,\theta)
={}&m_{\rm w}^2 I_2
+p^2\left[d_{2,0}I_2+d_{2,2}\mathsf M(\theta)\right]
\\
&+p^4\mathsf W_4(\theta)
+O(p^6),
\end{aligned}
\label{app:eq:wall-matrix-expansion}
\end{equation}
where
\begin{equation}
\begin{aligned}
m_{\rm w}^2&=\frac{32K}{3},\\
d_{2,0}&=\frac{3J-8K}{6},
\qquad
d_{2,2}=\frac{3J+4K}{6},
\end{aligned}
\label{app:eq:wall-expansion-coefficients}
\end{equation}
and
\begin{equation}
\mathsf M(\theta)
=-
\begin{pmatrix}
\cos(2\theta-\pi/3)&\sin(2\theta-\pi/3)\\
\sin(2\theta-\pi/3)&-\cos(2\theta-\pi/3)
\end{pmatrix}.
\label{app:eq:angular-matrix}
\end{equation}
Because $\mathsf M^2=I_2$, the two eigenvalues at order $p^2$ are independent of $\theta$.  In the tetrahedral regime with $3J+4K>0$, they are $d_{2,0}-d_{2,2}=-2K$ and $d_{2,0}+d_{2,2}=J-2K/3$.  The corresponding eigenvectors depend on $\theta$, but this dependence only selects the polarization within the internal doublet and does not yet produce an orientational energy anisotropy.

Retaining the fourth-order terms and carrying out the perturbative diagonalization gives
\begin{align}
\lambda_{<}(k,\theta)
={}&\frac{32K}{3}-2Kp^2
+p^4\left(\frac{2K}{9}+\frac{J}{96}\right)\nonumber\\
&+p^4\left(\frac{7K}{72}+\frac{J}{96}\right)\cos(6\theta)
+O(p^6),
\label{app:eq:lower-wall-branch}\\
\lambda_{>}(k,\theta)
={}&\frac{32K}{3}+\left(J-\frac{2K}{3}\right)p^2
+p^4\left(\frac{4K}{9}-\frac{7J}{96}\right)\nonumber\\
&-p^4\left(\frac{7K}{72}+\frac{J}{96}\right)\cos(6\theta)
+O(p^6).
\label{app:eq:upper-wall-branch}
\end{align}
The eigenvalues are independent of angle at order $k^2$, although the corresponding eigenvectors rotate within the internal doublet as $\theta$ is varied.  Degenerate perturbation theory then produces the first orientational dependence of the optimized eigenvalues at order $k^4$.  This differs from the analytic expansion of a nondegenerate scalar mode: the full $2\times2$ kernel remains analytic in $k_x$ and $k_y$, while its individual eigenvalue branches inherit the direction dependence of the eigenvectors at the degeneracy.  As a check, the sum of Eqs.~\eqref{app:eq:lower-wall-branch} and \eqref{app:eq:upper-wall-branch} reproduces the expansion of $\operatorname{Tr}\mathcal K_{\rm w}$, and the anisotropic contributions cancel between the two branches.

At $J=0$, the lower branch reduces to the particularly transparent form
\begin{equation}
\begin{aligned}
\lambda_{<}(k,\theta)
={}&\frac{32K}{3}-2Kp^2\\
&+Kp^4\left[
\frac{2}{9}+\frac{7}{72}\cos(6\theta)
\right]
+O(p^6).
\end{aligned}
\label{app:eq:J0-lower-branch}
\end{equation}
The negative coefficient of $p^2$ does not signal an instability of the tetrahedral state: the mode remains gapped, and the complete lattice kernel is nonnegative in its stability region.  Rather, it indicates that the gapped relative-amplitude mode softens initially away from $\mathbf k=0$.  An interface expansion in this projected mode must therefore retain the fourth-order term, or the full lattice kernel. This negative dispersion coefficient of the gapped relative-amplitude mode is distinct from the positive leading chirality-gradient coefficient $c$ in Eq.~\eqref{eq:anisotropic-chiral-gl}.

To connect the doublet to wall orientation, consider a straight wall with normal $\hat{\mathbf n}=(\cos\theta,\sin\theta)$ and normal coordinate $z=\hat{\mathbf n}\cdot\mathbf r$. A slowly varying doublet envelope $\boldsymbol{\eta}(z)$ has wave vector $\mathbf k=q\hat{\mathbf n}$. Normalize the envelope so that its sublattice components in the local transverse frames are $v_{--,\mu}\boldsymbol{\eta}$. With $\boldsymbol{\eta}_q=\int dz\,e^{-iqz}\boldsymbol{\eta}(z)$, the harmonic energy of a localized envelope per unit wall length is
\begin{equation}
\frac{E_{\rm w}^{(2)}}{L_\parallel}
=
\frac{1}{2\mathcal A_{\rm m}}
\int\frac{dq}{2\pi}\,
\boldsymbol{\eta}_{q}^{\dagger}
\mathcal K_{\rm w}(q\hat{\mathbf n})
\boldsymbol{\eta}_q ,
\label{app:eq:wall-harmonic-energy}
\end{equation}
where $\mathcal A_{\rm m}=4|\mathbf a_1\times\mathbf a_2|$ is the area of a magnetic unit cell. In the unfolded Brillouin zone these Fourier components give sidebands around the three $M$ points.

A planar chiral wall joins opposite chiral sectors and is a finite-amplitude spin configuration. Its tension is defined by the relaxed excess energy per unit length,
\begin{equation}
\sigma(\theta)
=
\min_{\text{planar wall at }\theta}
\frac{\mathcal H-\mathcal H_{\rm bulk}}{L_\parallel},
\label{app:eq:wall-tension-definition}
\end{equation}
where $\mathcal H_{\rm bulk}$ is the energy of the same area in the bulk state, and the wall separates opposite chiralities imposed far from its core. The quadratic kernel contributes to this energy through relative-amplitude distortions. In a profile projected onto the lower branch with amplitude $\eta(z)$, its gradient contribution is
\begin{equation}
\frac{F_\theta^{\rm grad}[\eta]}{L_\parallel}
=
\frac{1}{2\mathcal A_{\rm m}}\int\frac{dq}{2\pi}\,
|\eta_q|^2\,[\lambda_{<}(|q|,\theta)-m_{\rm w}^2] .
\label{app:eq:nonlocal-interface-functional}
\end{equation}
Subtracting $m_{\rm w}^2$ separates the gradient term from the local potential. This projection does not replace the nonlinear minimization in Eq.~\eqref{app:eq:wall-tension-definition}.

Equations~\eqref{app:eq:lower-wall-branch} and \eqref{app:eq:nonlocal-interface-functional} give, at long wavelengths,
\begin{equation}
\begin{aligned}
\frac{F_\theta^{\rm grad}[\eta]}{L_\parallel}
={}&\frac{1}{2\mathcal A_{\rm m}}\int dz\,\Big\{
d_2a^2(\partial_z\eta)^2\\
&\quad+a^4[d_{4,0}+d_{4,6}\cos(6\theta)]
(\partial_z^2\eta)^2+\cdots\Big\},
\end{aligned}
\label{app:eq:local-interface-functional}
\end{equation}
with
\begin{equation}
\begin{aligned}
d_2&=-2K,\\
d_{4,0}&=\frac{2K}{9}+\frac{J}{96},\qquad
d_{4,6}=\frac{7K}{72}+\frac{J}{96}.
\end{aligned}
\label{app:eq:local-interface-coefficients}
\end{equation}
To leading order in the sixfold term, the angular correction for a reference profile $\eta_0(z)$ is
\begin{equation}
\delta\sigma(\theta)
=
\frac{a^4d_{4,6}}{2\mathcal A_{\rm m}}\cos(6\theta)
\int dz\,(\partial_z^2\eta_0)^2 .
\label{app:eq:tension-anisotropy}
\end{equation}
For $d_{4,6}>0$ this contribution selects the normals
\begin{equation}
\theta_{\rm n}=\frac{\pi}{6}+\frac{n\pi}{3},
\qquad n\in\mathbb Z .
\label{app:eq:preferred-normals}
\end{equation}
Their tangents are the three unoriented principal bond axes. This is the convention $\theta_0=\pi/6$ modulo $\pi/3$ in Sec.~\ref{subsec:anisotropic-tdgl}.

At $J=0$ and for a wall of width $\xi$, the ratio of the sixfold term to the magnitude of the quadratic term in the projected dispersion scales as
\begin{equation}
\frac{|\delta\lambda_6|}{|\delta\lambda_2|}
\sim
\frac{7}{144}\left(\frac{a}{\xi}\right)^2
\label{app:eq:anisotropy-estimate}
\end{equation}
for $q\sim\xi^{-1}$. The orientational correction in this expansion decreases for broad profiles. This ratio is not the relative line-tension anisotropy $\varepsilon=|\sigma_6|/\sigma_0$ of Sec.~\ref{subsec:anisotropic-tdgl}. The nonlinear wall profile determines that ratio. The preference for a bond axis is also distinct from the straightening of a wall segment at positive interfacial stiffness.

\subsection{Anisotropic energy as a functional of the scalar field}
\label{app:phi-only-anisotropy}

The angle in Eq.~\eqref{eq:anisotropic-chiral-gl} is shorthand for the direction of $\boldsymbol{\nabla}\phi$. The standard homogeneous-extension formulation makes this explicit~\cite{WheelerMcFadden1996,TaylorCahn1998}. For a vector $\mathbf p$, define
\begin{equation}
\Psi(\mathbf p)=|\mathbf p|A(\mathbf p/|\mathbf p|),
\qquad
\Psi(\mathbf0)=0,
\label{app:eq:homogeneous-anisotropy}
\end{equation}
where the argument of $A$ now specifies a unit direction. Since $\Psi(\lambda\mathbf p)=\lambda\Psi(\mathbf p)$ for $\lambda>0$, the function is homogeneous of degree one. The functional can be written without an angle field as
\begin{equation}
\begin{aligned}
\mathcal F_{\rm an}[\phi]
=\int d^2r\,\biggl[
V(\phi)+\frac c2\Psi(\boldsymbol{\nabla}\phi)^2
+\frac b2(\nabla^2\phi)^2
\biggr].
\end{aligned}
\label{app:eq:phi-only-functional}
\end{equation}
For nonzero $\mathbf p$, the derivative of $\Psi^2/2$ is $\Psi\,\partial_{\mathbf p}\Psi=A^2\mathbf p+AA'\mathsf R_{\pi/2}\mathbf p$. Its continuous extension is zero at $\mathbf p=0$, yielding Eq.~\eqref{eq:anisotropic-chiral-tdgl}. No additional dynamical orientation variable is introduced.

For the sixfold choice, an explicitly Cartesian expression follows by rotating the gradient components: $q_x=\cos\theta_0\,\partial_x\phi+\sin\theta_0\,\partial_y\phi$ and $q_y=-\sin\theta_0\,\partial_x\phi+\cos\theta_0\,\partial_y\phi$. Then
\begin{equation}
\begin{aligned}
P_6(\mathbf q)
&=q_x^6-15q_x^4q_y^2+15q_x^2q_y^4-q_y^6,\\
\cos[6(\theta-\theta_0)]
&=\frac{P_6(\mathbf q)}{(q_x^2+q_y^2)^3},
\end{aligned}
\label{app:eq:cartesian-sixfold}
\end{equation}
and the gradient-energy density is
\begin{equation}
f_{\rm grad}
=\frac c2|\mathbf q|^2
\left[1-\varepsilon\frac{P_6(\mathbf q)}{|\mathbf q|^6}\right]^2,
\label{app:eq:cartesian-gradient-energy}
\end{equation}
with value zero at $\mathbf q=0$. Equations~\eqref{app:eq:cartesian-sixfold} and \eqref{app:eq:cartesian-gradient-energy} are the algebraic specialization of the homogeneous construction to the sixfold harmonic. Although local and homogeneous of degree two, $f_{\rm grad}$ is not a quadratic polynomial in $\partial_x\phi$ and $\partial_y\phi$. It therefore need not have a direction-independent Hessian at zero gradient. This effective interfacial construction should not be identified with the analytic harmonic spin kernel of Appendix~\ref{app:fluctuation-kernel}.

\subsection{Interface geometry and interfacial stiffness}
\label{app:interface-geometry}

We give the geometrical reduction and stiffness expansion underlying the physical discussion in Sec.~\ref{subsec:anisotropic-tdgl}. The wall is parameterized by Eq.~\eqref{eq:wall-parametrization}, with fixed reference normal $\mathbf n_0$ at angle $\bar\theta$ and tangent $\mathbf t_0$ its counterclockwise $90^\circ$ rotation.

The local slope $m(x)=\partial_xh$ determines both the tangent and the normal of the wall. Differentiating Eq.~\eqref{eq:wall-parametrization} and normalizing gives
\begin{equation}
	\mathbf t(x)=\frac{\mathbf t_0+m\mathbf n_0}{\sqrt{1+m^2}},\qquad  \mathbf n(x)=\frac{\mathbf n_0-m\mathbf t_0}{\sqrt{1+m^2}}.
\label{eq:wall-local-frame}
\end{equation}
Thus, the local normal angle and arc-length element are
\begin{equation}
\begin{aligned}
\theta(x)&=\bar\theta-\arctan m(x),\\
ds&=\sqrt{1+m^2}\,dx.
\end{aligned}
\label{eq:wall-graph-geometry}
\end{equation}
The sign in the angular relation follows from the chosen orientation of $\mathbf t_0$ and $\mathbf n_0$. Curvature measures the rotation of the normal per unit arc length. With the convention $\kappa=d\theta/ds$, these relations give
\begin{equation}
	\kappa(x)=\frac{-\partial_xm}{(1+m^2)^{3/2}} =\frac{-\partial_x^2h}{[1+(\partial_xh)^2]^{3/2}}.
\label{eq:wall-graph-curvature}
\end{equation}
In particular, a constant slope describes a straight wall, whereas curvature requires a spatially varying slope.

Substituting these relations into Eq.~\eqref{eq:regularized-line-energy} gives the exact graph form of the effective line model,
\begin{equation}
\mathcal F_{\rm int}
=\int dx\left[g(m)+
\frac{\mathcal B(\partial_xm)^2}{2(1+m^2)^{5/2}}\right].
\label{app:eq:graph-bend-energy}
\end{equation}
\begin{equation}
g(m)=\sqrt{1+m^2}\,
\sigma\!\left(\bar\theta-\arctan m\right).
\label{eq:projected-wall-energy}
\end{equation}
The function $g(m)$ is the line-tension energy per unit projected length along $x$. Its angular argument accounts for the change in wall orientation, while the square root accounts for the additional wall length. The second term in Eq.~\eqref{app:eq:graph-bend-energy} separately penalizes changes of slope along the wall.

The interfacial stiffness follows directly by expanding this functional about the reference straight wall, $m=0$. The projected tension has the expansion
\begin{equation}
\begin{aligned}
g(m)={}&\sigma(\bar\theta)-\sigma'(\bar\theta)m\\
&+\frac12\left[\sigma(\bar\theta)+\sigma''(\bar\theta)\right]m^2
+O(m^3),
\end{aligned}
\label{eq:projected-tension-expansion}
\end{equation}
where primes denote angular derivatives. The second derivative of $g$ at zero slope is therefore $\widetilde{\sigma}(\bar\theta)$, with $\widetilde{\sigma}$ defined in Eq.~\eqref{eq:interfacial-stiffness}. The contribution $\sigma$ arises from increasing the wall length, whereas $\sigma''$ accounts for the change in orientation. The term linear in $m=\partial_xh$ integrates to an endpoint contribution and vanishes for fixed endpoint displacements. Expanding the curvature term to the same order gives $\mathcal B(\partial_x^2h)^2/2$, yielding Eq.~\eqref{eq:wall-distortion-energy}. Thus, stiffness and curvature regularization arise within the same height functional, rather than from distinct descriptions of the wall.

For the tension contribution $\mathcal F_\sigma=\int\sigma(\theta)\,ds$, the identity $g''(m)=\widetilde{\sigma}(\theta)/(1+m^2)^{3/2}$ further gives $\delta\mathcal F_\sigma/\delta h=-\partial_xg'(m)=\widetilde{\sigma}(\theta)\kappa$. Relating the resulting normal force to the velocity through the positive mobility $M(\theta)$ gives the anisotropic Allen--Cahn relation stated in Sec.~\ref{subsec:anisotropic-tdgl}. The energy determines the force, while the mobility specifies the dissipative dynamics.

For a single $p$-fold angular harmonic, with integer $p\geq2$, the tension and stiffness are
\begin{equation}
\begin{aligned}
\sigma_p(\theta)&=\sigma_0[1-\varepsilon\cos p(\theta-\theta_0)],\\
\widetilde{\sigma}_p(\theta)
&=\sigma_0[1+(p^2-1)\varepsilon\cos p(\theta-\theta_0)].
\end{aligned}
\label{eq:mfold-stiffness}
\end{equation}
The stiffness first vanishes at $\varepsilon_c=1/(p^2-1)$, the standard threshold for unstable orientations in this single-harmonic model~\cite{TaylorCahn1998,EgglestonMcFaddenVoorhees2001,TschukinEtAl2017}. For sixfold anisotropy, $\varepsilon_c=1/35$~\cite{YuanEtAl2014}. Above this threshold, the stiffness is negative near the high-tension normal $\theta_{\rm h}=\theta_0+\pi/6$. Equation~\eqref{eq:wall-distortion-energy} then shows how sufficiently long-wavelength distortions lower the energy, while the positive curvature penalty suppresses arbitrarily short-wavelength variations. The nonlinear dependence of $g(m)$ selects the orientations of the resulting straight segments. This continuum threshold characterizes the effective angular tension; it is not a microscopic criterion for lattice-pinned corners.

\subsection{Stationary profiles of the regularized interface}
\label{app:continuum-bends}

The effective line model in Eq.~\eqref{eq:regularized-line-energy} is the standard starting point for regularized corner profiles~\cite{Spencer2004,Wheeler2006,TorabiEtAl2009}. A fixed-profile reduction of Eq.~\eqref{eq:anisotropic-chiral-gl} illustrates the origin of its curvature penalty. Let $\Phi(z)$ be a locally planar profile, with $z$ the normal distance from the wall. In normal coordinates the area element is $(1+\kappa z)\,ds\,dz$, and
\begin{equation}
\nabla^2\phi
=\Phi''(z)+\frac{\kappa}{1+\kappa z}\Phi'(z).
\label{app:eq:normal-laplacian}
\end{equation}
Here primes denote derivatives with respect to $z$. Expanding the squared Laplacian at fixed profile gives the positive quadratic-curvature contribution
\begin{equation}
\mathcal B_{\rm fixed}
=b\int dz\,[\Phi'(z)]^2.
\label{app:eq:fixed-profile-bending}
\end{equation}
For the symmetric planar profile, terms linear in curvature vanish on integration. We retain the resulting effective tension and curvature-squared energy, taking $\mathcal B$ constant near the reference orientation. The reduction assumes wall thickness small compared with the rounding length and radii of curvature. Relaxation of the transverse profile can modify its coefficients; it is not an exact sharp-interface equivalence of the squared-Laplacian and Willmore regularizations~\cite{TorabiEtAl2009,Philippe2021,PhilippeHenryPlapp2022}.

The stationary profile follows from the graph energy in Eq.~\eqref{app:eq:graph-bend-energy}.
A fixed height difference between endpoints fixes $\int m\,dx$. Introducing its multiplier $\lambda$ and using translation invariance in $x$ gives
\begin{equation}
\begin{aligned}
\frac{\mathcal B(\partial_xm)^2}{2(1+m^2)^{5/2}}
={}&g(m)-g(m_-)\\
&-\lambda(m-m_-),
\end{aligned}
\label{app:eq:bend-first-integral}
\end{equation}
where $m_-$ is the slope of the left arm. The right arm, $m_+$, must satisfy $g'(m_\pm)=\lambda$ and $g(m_+)-\lambda m_+=g(m_-)-\lambda m_-$. Geometrically these conditions select two points sharing a common tangent to $g$, the familiar coexistence construction for the two wall orientations~\cite{Spencer2004,Wheeler2006}.

For the symmetric corner, we specialize the reference frame to $\bar\theta=\theta_{\rm h}$. The projected tension becomes
\begin{equation}
g(m)=\sigma_0\sqrt{1+m^2}
\left[1+\varepsilon\cos(6\arctan m)\right].
\label{eq:high-tension-projected-energy}
\end{equation}
Reflection symmetry about this reference orientation makes $g(m)$ even. Just above $\varepsilon_c$, its small-slope expansion is
\begin{equation}
g(m)=g(0)-\frac{r_m}{2}m^2+\frac{u_m}{4}m^4+O(m^6),
\label{eq:bend-slope-energy}
\end{equation}
where $r_m=\sigma_0(35\varepsilon-1)>0$ and $u_m=\sigma_0(455\varepsilon-1)/2>0$. In particular, $r_m=-\widetilde{\sigma}(\theta_{\rm h})$: the negative quadratic term is precisely the loss of stiffness identified above. The two minima, $m=\pm m_\star$ with $m_\star=\sqrt{r_m/u_m}$, specify the slopes of the straight arms. A corner connects these two slopes through a localized variation of the same wall profile $h(x)$, with its rounding controlled by $\mathcal B$.

The exact arm-selection conditions above reduce near $\varepsilon_c$ to the symmetric pair $m_\pm=\pm m_\star$, with $\lambda=0$. The curvature factor in Eq.~\eqref{app:eq:bend-first-integral} approaches unity, so the first integral becomes
\begin{equation}
\frac{\mathcal B}{2}(\partial_xm)^2
=\frac{u_m}{4}(m^2-m_\star^2)^2.
\label{app:eq:small-slope-first-integral}
\end{equation}
The monotonic solution obeys $\partial_xm=\sqrt{u_m/(2\mathcal B)}(m_\star^2-m^2)$. Separation of variables gives the hyperbolic-tangent slope and, on a second integration, the logarithmic-cosh height profile in Eq.~\eqref{eq:bend-profile}. This is the ordinary double-well connection applied to the slope, not a new microscopic spin defect.

The two equal terms in Eq.~\eqref{app:eq:small-slope-first-integral} give the core energy relative to the arms,
\begin{equation}
\begin{aligned}
E_{\rm c}
&=\mathcal B\int dx\,(\partial_xm)^2\\
&=\frac{4\mathcal Bm_\star^2}{3\ell_{\rm b}}
=\frac{2\sqrt{2\mathcal B}\,r_m^{3/2}}{3u_m}.
\end{aligned}
\label{app:eq:corner-core-energy}
\end{equation}
These expressions describe the near-threshold, small-slope limit of the effective interface theory. The boundary slopes fix the two arms, while continuous translation of the corner remains a zero mode. Lattice-scale pinning and the fixed-exterior microscopic Hessian are separate properties of the spin model.

\bibliography{ref}

\end{document}